\documentclass[10pt]{article}
\usepackage{makecell}
\usepackage{bm}
\usepackage[a4paper,left=1.7cm,right=1.7cm,top=1.8cm,bottom=2cm]{geometry}
\usepackage{amsmath,amssymb}
\usepackage{tabularx}
\usepackage{graphicx}
\usepackage{xcolor}
\usepackage{booktabs}
\usepackage{dblfloatfix}
\usepackage{soul}
\usepackage{cite}
\usepackage{array}
\usepackage{hyperref}
\usepackage{xr-hyper}

\usepackage{microtype}

\hypersetup{
    hidelinks
}

\begin{document}

\twocolumn[
\begin{center}
\begin{minipage}{\textwidth}

\centering


{\LARGE\bfseries
A Low-Anisotropy Optically Polarizable Vacancy Defect
in Diamond for Nuclear Hyperpolarization
\par}

\vspace{0.35cm}


{\large
Yuliya Mindarava$^{1,*}$,
Martin C.~Korzeczek$^{2}$,
Lev Kazak$^{1}$,
Shinobu Onoda$^{3}$,
Wolfgang Knolle$^{4}$,
Hirokazu Tsuji$^{5}$,
Yutaka Kobayashi$^{5}$,
Junichi Isoya$^{6}$,
R\'emi Blinder$^{1}$,
Martin B.~Plenio$^{2,7}$,
Fedor Jelezko$^{1,7}$
\par}

\vspace{0.25cm}


{\small
$^{1}$ Institute for Quantum Optics, Ulm University, Ulm, Germany

$^{2}$ Institute of Theoretical Physics, Ulm University, Ulm, Germany

$^{3}$ Takasaki Institute for Advanced Quantum Science,
National Institutes for Quantum Science and Technology (QST),
Takasaki, Gunma, Japan

$^{4}$ Leibniz Institute of Surface Engineering, Leipzig, Germany

$^{5}$ Advanced Materials Laboratory,
Sumitomo Electric Industries Ltd., Itami, Hyogo, Japan

$^{6}$ Institute of Pure and Applied Sciences,
University of Tsukuba, Tsukuba, Ibaraki, Japan

$^{7}$ Centre for Integrated Quantum Science and Technology (IQST),
Ulm, Germany

\vspace{0.1cm}

$^{*}$ Corresponding author: \href{mailto:yuliya.mindarava@uni-ulm.de}
{yuliya.mindarava@uni-ulm.de}
\par}

\vspace{0.4cm}


\raggedright

\textbf{Abstract}

\vspace{0.15cm}

\small
Optically polarized defects in diamond offer a route to room-temperature nuclear hyperpolarization, but commonly exhibit large zero-field splittings that limit polarization transfer in randomly oriented ensembles. Here, we investigate the excited quintet state of the neutral vacancy ($V^{0}({}^{5}A_{2})$), whose cubic symmetry suppresses all second-order zero-field splitting terms. Using electron paramagnetic resonance, we determine a fourth-order splitting parameter of $|a|/(2\pi)=16.2~\mathrm{kHz}$ and characterize the spin properties of the excited quintet. In diamond with natural isotopic abundance, we measure an inhomogeneous dephasing time of 3.7~$\mu$s, an effective Hahn-echo coherence time of 18.4~$\mu$s, and an effective lifetime of 0.6~ms. We further demonstrate room-temperature $^{13}\mathrm{C}$ hyperpolarization in bulk single-crystal diamond using a spin-2-adapted polarization-transfer sequence, achieving a nuclear magnetic resonance signal enhancement of 6280 relative to thermal equilibrium at a polarization field of $0.34~\mathrm{T}$. These results establish the neutral-vacancy quintet as a promising platform for room-temperature nuclear hyperpolarization, particularly in randomly oriented diamond particles, including nanodiamonds.

\end{minipage}
\end{center}

\vspace{0.5cm}
]


\section{Introduction}
Diamond is an attractive solid-state platform for quantum technologies because it hosts a broad range of optically stable point defects with useful spin and optical properties \cite{Doherty2013,Wu2016,Pezzagna2021}. In particular, optically polarizable defects in diamond have emerged as versatile systems for quantum sensing, nanoscale thermometry, and dynamic nuclear polarization (DNP) \cite{london2013,Wu2016,King2015,Ajoy2018}. As thermal nuclear spin polarization is intrinsically low under ambient conditions, conventional nuclear magnetic resonance (NMR) and magnetic resonance imaging (MRI) suffer from poor sensitivity. Hyperpolarization methods can overcome this limitation by increasing nuclear spin polarization by several orders of magnitude~\cite{Eills2023}. In this context, optically driven hyperpolarization in diamond is especially attractive because it can operate under ambient conditions and does not inherently require cryogenic temperatures \cite{Fischer2012,King2015,Ajoy2018}.

Among diamond-based materials, nanodiamonds are particularly promising for biological and biomedical applications because of their chemical stability, biocompatibility, and low cytotoxicity \cite{Wu2016,Waddington2017}. Nitrogen-vacancy (NV) centers are the most extensively studied optically active defect in diamond and have become the benchmark platform for spin-based quantum technologies \cite{Doherty2013,Wu2016}. We previously demonstrated that the properties of NV centers enable generating $^{13}$C hyperpolarization in nanodiamonds~\cite{Blinder_hyperpol}, highlighting their potential for high-sensitivity NMR and MRI.

Despite these advantages, the NV center is not ideal for hyperpolarization in randomly oriented micro- and nanodiamond ensembles. Its large ground-state zero-field splitting (ZFS), $D \approx  2\pi\times 2.87$~GHz, gives rise to strong orientation-dependent spectral broadening in diamond powders and nanodiamonds \cite{Blinder_hyperpol,Ajoy2018,Edmonds2011}. 
This broadening substantially limits the efficiency of protocols based on microwave driving, thereby lowering the achievable hyperpolarization levels. Reduced spectral anisotropy is therefore desirable for efficient DNP in randomly oriented diamond ensembles.


Alongside NV, several other diamond defects have been shown to exhibit optical spin polarization at room temperature (as summarized in Table 1).  Defects such as SiV$^0$, ST1 or ST2 nevertheless exhibit substantial spectral anisotropy, reflected by zero-field splittings in the hundreds-of-megahertz to gigahertz range and,
in some cases, by additional non-axial splitting terms~\cite{Doherty2013,Green2017,Balasubramanian2019,Foglszinger2026}. Consequently, these defects still produce
broad orientation-dependent resonance manifolds in randomly oriented
particles.

\begin{table*}[t]
\centering
\caption{Representative optically polarizable defects in diamond
for which optical spin polarization has been demonstrated at
room temperature. For $\mathrm{SiV}^{0}$, room-temperature spin
polarization is weak but experimentally resolved~\cite{Green2017}.
Zero-field-splitting parameters are expressed as angular frequencies.}
\label{tab:rt_optically_polarizable_defects}

\small
\setlength{\tabcolsep}{6pt}
\renewcommand{\arraystretch}{1.2}

\begin{tabular}{
    c c c p{5.0cm} c
}
\toprule
Defect & Temperature & Optical wavelength & Anisotropy / ZFS & Spin $S$ \\
\midrule

NV$^{-}$~\cite{Doherty2013}
& $\sim 300$~K
& 532~nm
& $D=(2\pi)\,2.87$~GHz
& 1 \\

SiV$^{0}$~\cite{Green2017}
& 292--300~K
& 532, 830, 915~nm
& $D=(2\pi)\,1.00$~GHz
& 1 \\

WAR5~\cite{WAR5}
& $\sim 300$~K
& 455~nm
& $D=(2\pi)\,2.89$~GHz
& 1 \\

ST1~\cite{Balasubramanian2019}
& $\sim 300$~K
& 532~nm
& \makecell[l]{$D=(2\pi)\,1.14$~GHz,\\
                $E=(2\pi)\,0.14$~GHz}
& 1 \\

ST2~\cite{Foglszinger2026}
& $\sim 300$~K
& 410~nm
& \makecell[l]{$D=(2\pi)\,1.38$~GHz,\\
                $E=(2\pi)\,0.886$~GHz}
& 1 \\

TR12~\cite{Foglszinger2022}
& $\sim 300$~K
& 532~nm
& \makecell[l]{$D=(2\pi)\,1.64$~GHz,\\
                $E=(2\pi)\,0.90$~GHz}
& 1 \\

$V^{0}({}^{5}A_{2})$~\cite{Wyk1995}
& $\sim 300$~K
& 365--410~nm
& \makecell[l]{Previous estimate: $|a|<(2\pi)\,1$~MHz;\\
                This work: $|a|=(2\pi)\,16.2$~kHz}
& 2 \\

\bottomrule
\end{tabular}
\end{table*}

In this context, the photoexcited $^{5}A_{2}$ state of the neutral monovacancy, hereafter referred to as $V^{0}({}^{5}A_{2})$, is a relatively unexplored candidate. The neutral and negatively charged monovacancies in diamond are traditionally associated with the GR1 and ND1 optical bands, respectively \cite{Davies1992}. 
Earlier work  showed, using electron paramagnetic resonance (EPR), that short-wavelength optical excitation in the ultraviolet range can populate the EPR-active quintet state, $V^{0}({}^{5}A_{2})$, at room temperature~\cite{Wyk1995}.
Unlike the more commonly studied optically polarizable spin-1 defects in diamond (see Table 1), this state belongs to a high-spin $S=2$ excited manifold and therefore represents a qualitatively different type of optically polarized defect. Most importantly for the present work, the conventional second-order zero-field splitting terms ($D$, $E$) in the spin Hamiltonian vanish owing to the defect T$_d$ symmetry. As a result, the EPR spectrum is governed primarily by weak,  higher-order contributions~\cite{Wyk1995}. The low magnitude of these contributions is expected to mitigate
inhomogeneous broadening arising from the orientation dependence of the spin Hamiltonian in randomly oriented particles, making this defect promising for DNP in micro- or nanodiamonds. In addition, vacancies can be generated efficiently by electron irradiation, which is already an established step in several routes to NV-center formation in diamond \cite{Meijer2005,Capelli2019, Davies1992, MINDARAVA_P1toNV}.

In this work, we investigate the ${}^{5}A_{2}$ excited state of the neutral vacancy in diamond using EPR. Building on the previously proposed spin Hamiltonian for this five-level system~\cite{Wyk1995}, we extract the absolute value of the fourth-order zero-field splitting parameter $a$, thereby refining the spin-Hamiltonian description. We obtain a value of $|a|/(2\pi)=16.2~\mathrm{kHz}$, corresponding to an exceptionally weak anisotropy that is four to five orders of magnitude smaller than the splittings of the other defects with optically polarizable spin states (see  Table~\ref{tab:rt_optically_polarizable_defects}). We further narrow down the possible spin-sublevel populations and characterize the coherence and relaxation properties of the defect.

Finally, we demonstrate bulk ${}^{13}\mathrm{C}$ hyperpolarization via the $V^{0}({}^{5}A_{2})$ defect in single-crystal diamond, yielding an enhancement over the thermal NMR signal of more than 6000-fold at $0.34~\mathrm{T}$. To the best of our knowledge, this is the first demonstration of optical nuclear hyperpolarization mediated by the ${}^{5}A_{2}$ state of the neutral vacancy in diamond. The combination of optical spin polarizability, weak spectral anisotropy, long coherence times, and compatibility with established electron-irradiation methods makes this defect a promising platform for future DNP
with nanodiamonds.

\section{Results}

\subsection{ Pulsed EPR characterization of the $V^{0}({}^{5}A_{2})$ state}
The $V^{0}({}^{5}A_{2})$ state was previously observed under excitation at 394 and 365~nm \cite{Wyk1995}. In the present work, we used an excitation wavelength of 405~nm, which we found to be effective in populating the $V^{0}({}^{5}A_{2})$ excited state. Although excitation at 405~nm is less efficient than at shorter UV wavelengths, it offered a practical advantage in our experimental setup, where higher excitation powers were achievable, thereby offsetting the lower excitation efficiency (see Supplementary Figure~S7). To characterize the intrinsic spin properties of the optically pumped $V^{0}({}^{5}A_{2})$ state, we performed the initial measurements in an isotopically purified $^{12}$C diamond sample (99.995\% $^{12}$C), in which the contribution of the $^{13}$C nuclear spin bath to hyperfine broadening and decoherence is minimized. This sample was used to characterize the spin Hamiltonian and measure the coherence times of the defect.

\begin{figure*}[t]
\centering
\includegraphics[width=0.85\linewidth]{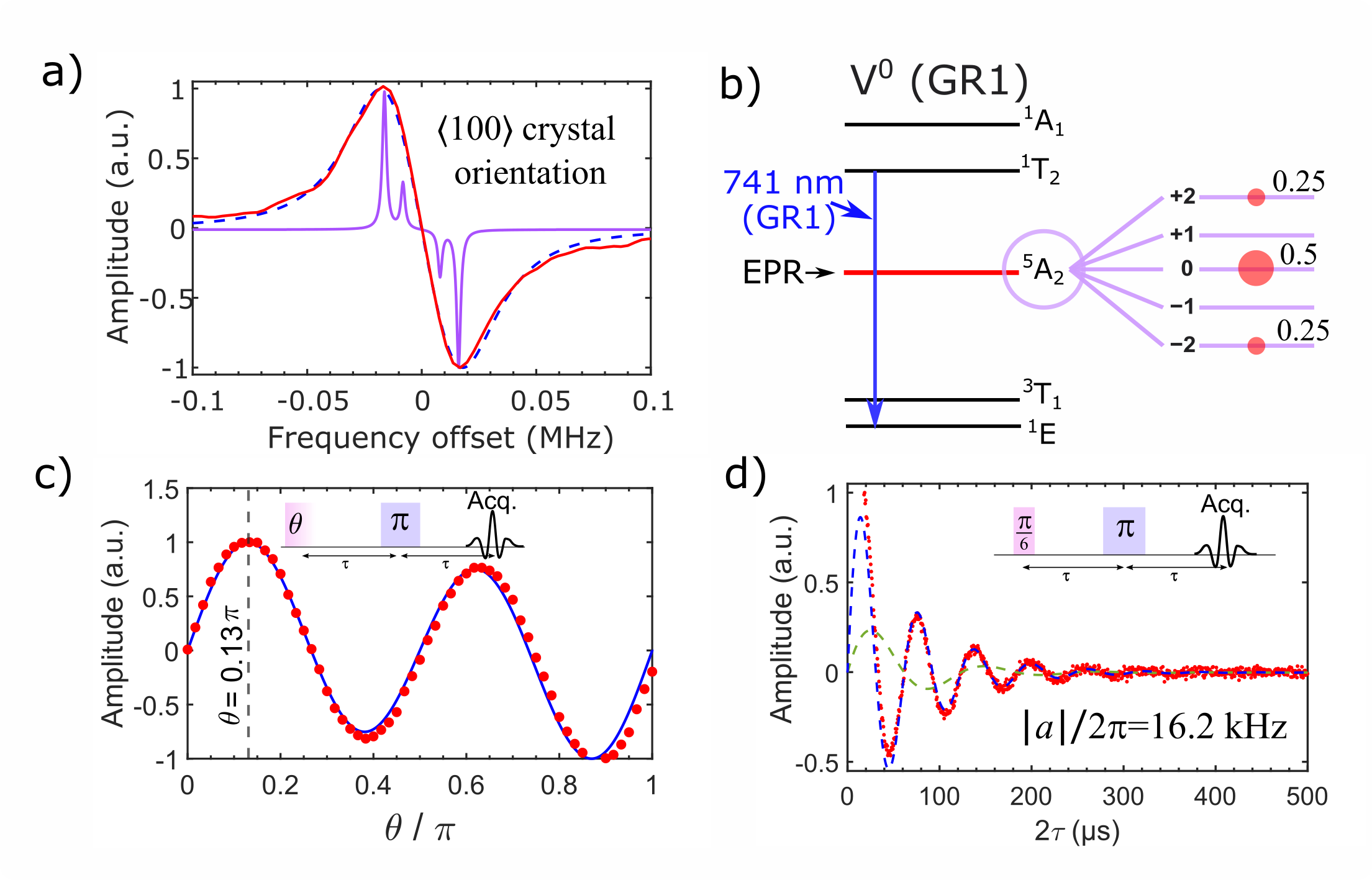}
\caption{Room-temperature pulsed-EPR characterization of the optically
populated $V^{0}({}^{5}A_{2})$ state in isotopically purified
${}^{12}\mathrm{C}$ diamond. (a) Fourier-transformed pulsed-EPR
spectrum (red) and corresponding simulations for $B_0$ aligned
along the $\langle100\rangle$ crystal direction. The broad-linewidth
simulation (blue dashed) reproduces the overall experimental
spectrum, while the narrow-linewidth simulation (purple solid)
resolves the individual transitions. Simulation details are
provided in Section~\ref{Methods_EPR}. (b) Energy-level structure of the
neutral vacancy~\cite{Saani_V0energy_2005}, showing the EPR-active $({}^{5}A_{2})$ state with
$S=2$ and the GR1 transition at $741~\mathrm{nm}$. The relative positions of the electronic states are schematic, as the ordering depends on the specific model. The circle diameters represent the 
distribution obtained under the assumption $a<0$ and maximal positive spin order $w=+1/2$ from the fit of the Hahn-echo decay in (d) with our spin-2 model. This reference distribution was used in the simulations shown in
panels (a) and (c). (c) Measured echo intensity (red) and corresponding simulation
(blue) as a function of the effective flip angle $\theta$ of the first
microwave pulse in a modified Hahn-echo sequence (shown in inset). The maximum occurs at
$\theta\approx0.13\pi$. (d) Hahn-echo modulation fitted using
Eq.~\ref{eq:echo_modulation}, yielding
$|a|/(2\pi)=16.2~\mathrm{kHz}$.
Red markers denote the experimental data, and dashed lines show the fitted
individual frequency components. The inset shows the sequence and effective flip angles.}
\label{fig:fig1}
\end{figure*}

The detected pulsed-EPR spectrum is consistent with the spectrum
previously assigned to the excited $^5A_2$ state of the neutral
vacancy~\cite{vanWyk1997} (Figure~1a). The $V^0(^5A_2)$ state
has $S=2$, corresponding to five spin sublevels and four allowed
magnetic-dipole transitions between adjacent levels (Figure~1b).
As visible in Fig.~\ref{fig:fig1}a, a narrow-linewidth simulation resolves these four transitions,
whereas the broader-linewidth simulation reproduces the overall
experimental spectrum, in which the individual transitions are
not resolved. Their overlap gives rise to the observed combination
of absorptive and emissive components, consistent with a
non-Boltzmann population of the quintet sublevels and optically
generated spin polarization.

To quantify the residual spectral anisotropy, we describe the spin system using the spin Hamiltonian~\cite{Wyk1995}
\begin{equation}
\begin{aligned}
\frac{\hat{H}}{\hbar}
={}&
\bm{g}\cdot\frac{\mu_{\mathrm{B}}}{\hbar}
\mathbf{B}\cdot\hat{\mathbf{S}}
\\
&+
\frac{a}{6}
\left[
\hat{S}_{x}^{4}
+\hat{S}_{y}^{4}
+\hat{S}_{z}^{4}
\right.\\
&\qquad\left.
-\frac{1}{5}S(S+1)(3S^{2}+3S-1)
\right].
\end{aligned}
\label{eq:V0_spin_hamiltonian}
\end{equation}
where $S=2$ is the electron spin, $\mathbf{g}=2.0033(1)$~\cite{vanWyk1997} is the isotropic electron-spin $g$-factor and $a$ is the fourth-order zero-field-splitting parameter; the $x$, $y$, and $z$ axes correspond to the crystallographic directions $[100]$, $[010]$, and $[001]$, respectively. The constant term in brackets uniquely ensures that the fourth-order spin operator is traceless within the $S=2$ manifold, but does not affect the transition frequencies. For the cubic $T_d$ symmetry of the neutral vacancy, the second-order zero-field-splitting interaction reduces to an orientation-independent scalar and therefore does not split the quintet manifold. Consequently, the leading contribution to the residual spectral anisotropy is the fourth-order term. The Hamiltonian does not include terms related to hyperfine interaction,  which is present in samples containing $^{13}$C nuclear spins. However, the main effect of these terms is to induce broadening of the EPR spectrum. The derivation of the effective fourth-order spin Hamiltonian and its orientation dependence are presented in the Supplementary Notes~1.1 and~1.2.


We next optimized the pulsed-EPR sequence used to probe the defect. The echo
intensity was measured experimentally as a function of the initial microwave
pulse length, expressed as an effective flip angle $\theta$, in a two-pulse
modified Hahn-echo sequence,
$$
(\theta-\tau-\pi-\tau),
$$
where the target for the first pulse (directed along the rotating-frame $x-$axis) is to implement the rotation operator $e^{-i\theta\hat{S}_x}$. The target for the refocusing pulse is to implement the rotation $e^{-i\pi\hat{S}_x}$. The flip angle is adjusted by varying the pulse length. The echo intensity exhibited a clear dependence
on the first-pulse length, and the experimentally measured maximum occurred at
an effective flip angle of $\theta\approx0.13\pi$
(Figure~\ref{fig:fig1}c). This optimum differs from the conventional $\pi/2$ condition for an initial state with magnetisation along the $z$-axis. As visible in Figure~\ref{fig:fig1}c, this value agrees well with the theoretical optimum
predicted from the multilevel $S=2$ model (see Supplementary Note~1.7). In the subsequent spin-property measurements, we
used $\theta=\pi/6$, which is close to that optimum.

We then extracted the fourth-order zero-field-splitting parameter by analyzing the Hahn-echo envelope modulation (see Supplementary Note~1.7). The echo amplitude was recorded as a function of the interpulse delay $\tau$, revealing oscillatory modulations superimposed on the coherence decay (Figure~\ref{fig:fig1}d). These oscillations arise from coherent evolution under the fourth-order zero-field-splitting interaction. Because this term commutes with the refocusing $\pi$ pulse, it is not refocused during the Hahn-echo sequence. It therefore evolves continuously throughout the sequence and remains observable in the echo envelope while inhomogeneous broadening is suppressed.

To avoid optical perturbation of the coherence dynamics, the Hahn-echo measurements used to determine the coherence times and extract the fourth-order splitting parameter $a$ were performed following optical preparation of the $V^{0}({}^{5}A_{2})$ state, with the 405~nm laser switched off before the microwave sequence so that the measured echo amplitude reflected exclusively the free evolution of the optically prepared state. The echo amplitude was recorded as a function of the interpulse delay $\tau$. Writing the total free-evolution time as $t=2\tau$, the signal intensity was fitted using the theoretically
predicted form for
$\mathbf{B}_{0}\parallel\langle100\rangle$ used in the experiment:
\begin{equation}
f(t)=A \exp(-t/T_{2})\left[
3\sin(at)+\sin(at/2)
\right],
\label{eq:echo_modulation}
\end{equation}
where $T_2$ describes the decay envelope and $a$ is the fourth-order splitting
parameter. The model assumes a cubic-symmetry spin order (see Supplementary Note~1.7), characterized by a spin-order weight $w$ ($-1/3\leq w\leq 1/2$). For $w>0$, this spin order corresponds to increased populations in the $m_S=0$ and $m_S=\pm 2$ states (see Figure~1b for illustration of the populations). The amplitude $A$ is proportional to the spin-order weight $w$ but also depends on the instrument's detection parameters and the number of active defects; therefore, $w$ cannot be inferred solely from the Hahn-echo measurement. A more complete model accounting for possible strain-induced variations in the second-order ZFS term, characterized by an average strength $D$ and a Lorentzian half-width $\Gamma_D$, arising from deviations from $T_d$ symmetry, is provided in Section~\ref{sec:methods_Hahn_echo_fit}. For other crystallite orientations, the characteristic frequencies are rescaled by an orientation-dependent factor, as described in the Supplementary Note~1.2. Following the initial preparation pulse, the spin state no longer commutes with the effective fourth-order Hamiltonian. Consequently, the transverse magnetization evolves during the free-precession periods on a characteristic timescale set by $2\pi/|a|$. Although inhomogeneous broadening suppresses the observable free-induction
signal on these timescales, the Hahn-echo sequence refocuses static dephasing
while preserving the evolution generated by the fourth-order interaction,
making the oscillatory modulation directly observable. The measured
oscillations therefore provide a direct measure of the magnitude of the
fourth-order splitting parameter. The fourth-order splitting parameter was determined to obey
\[
\frac{|a|}{2\pi}=16.2\pm0.3~\mathrm{kHz}.
\]
The uncertainty accounts for the possible deviation of the magnetic field from the
$\langle 100\rangle$ alignment, which introduces an additional uncertainty through
the orientation factor $\kappa$.
It also accounts for the difference in the values of $|a|$ obtained with and
without strain parameters in the fit model. Both models provide similarly good
descriptions of the measured Hahn-echo modulation (see Supplementary
Note~1.7.1).
The sign of $a$ and the spin-order weight $w$ cannot be determined from the present Hahn-echo measurement,
which directly resolves only the magnitudes of the oscillation frequencies. The magnitude of $a$ is four to five orders of magnitude smaller than the zero-field splittings characteristic of other room-temperature defects summarized in Table~\ref{tab:rt_optically_polarizable_defects}, confirming the extremely low spin Hamiltonian anisotropy of the $V^{0}({}^{5}A_{2})$ state.



Together, these measurements refine the $V^{0}({}^{5}A_{2})$ spin Hamiltonian
and establish its key advantage for hyperpolarization: optical spin
polarization combined with low spectral anisotropy. Next, as the ultimate step before implementing ${}^{13}\mathrm{C}$ hyperpolarization, we investigate relevant spin properties.

\subsection{Spin properties of the $V^{0}({}^{5}A_{2})$ state}
\begin{figure*}[t]
\centering
\includegraphics[width=0.9\linewidth]{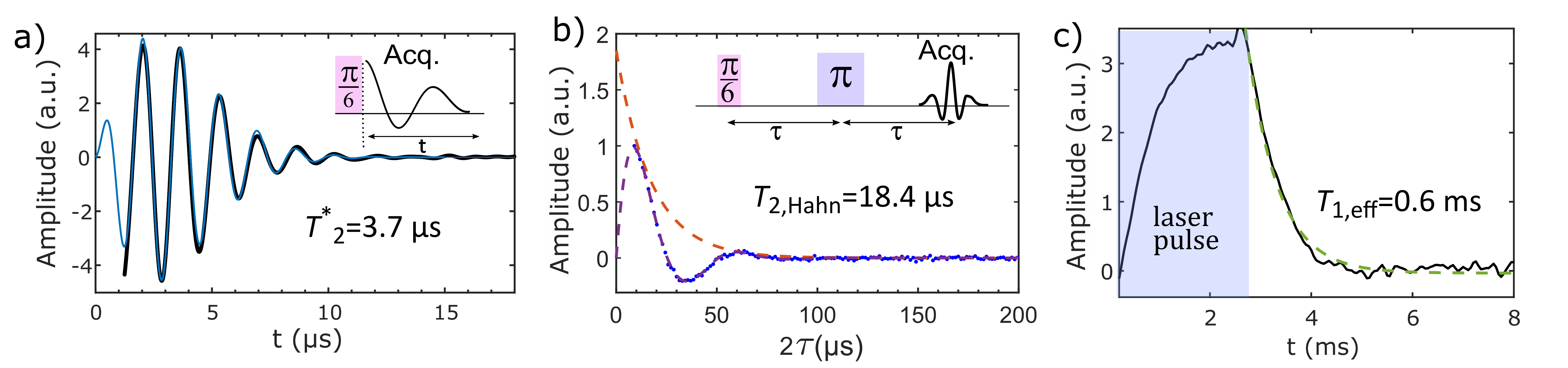}
\caption{Spin properties of the $V^{0}({}^{5}A_{2})$ state in diamond with natural-abundance $^{13}\mathrm{C}$. (a) Representative free-induction decay (black) and corresponding fit (blue), used to determine $T_2^*$. The apparent time offset results from detector dead time following the microwave pulse; further details are provided in the Supplementary Note~2. (b)  Hahn-echo decay (blue dots) fitted using Eq.~\ref{eq:fullT2fit} (purple dashed line), together with the exponential decay contribution (red dashed line), corresponding to the coherence time $T_{2,\mathrm{Hahn}}$ extracted from Eq.~\ref{eq:fullT2fit}. (c) Evolution of the $V^{0}({}^{5}A_{2})$ signal during optical pumping and subsequent decay (black solid line). The decay is fitted with an exponential function (green dashed line) to determine the effective lifetime, $T_{1,\mathrm{eff}}$, after the laser pulse. This effective lifetime reflects both spin–lattice relaxation and decay of the ${}^{5}A_{2}$ state. Insets show the corresponding pulse sequences and the extracted decay times.}
\label{fig:fig2}
\end{figure*}

The spin properties of the optically pumped $V^{0}({}^{5}A_{2})$ state were characterized using free-induction decay, Hahn-echo, and  lifetime measurements. In the natural-abundance diamond sample used for $^{13}$C hyperpolarization, the inhomogeneous dephasing time was $T_2^* \approx 3.7~\mu\mathrm{s}$. A substantially longer inhomogeneous dephasing time of $T_2^* \approx 8.4~\mu\mathrm{s}$ was measured in the isotopically purified $^{12}$C diamond sample. The effective Hahn-echo decay time of the dominant frequency contribution was ($T_{2,\mathrm{Hahn}} \approx 18.4~\mu\mathrm{s}$), as determined using the strain-aware fit described in  Section~\ref{sec:methods_Hahn_echo_fit}. This effective decay time accounts for both decoherence and strain-induced contributions.
We measure the characteristic time $T_{1,\mathrm{eff}}$ over which the specific populations of the $V^{0}({}^{5}A_{2})$ state giving rise to the EPR signal persist after the illumination is switched off. The measurement and pulse sequence are shown in Figure~\ref{fig:fig2}, yielding $T_{1,\mathrm{eff}} \approx 0.6~\mathrm{ms}$. This effective lifetime is determined by both spin-lattice relaxation, characterized by $T_1$, and the decay of the ${}^{5}A_2$ excited state, characterized by its lifetime $T_D$. These contributions cannot be distinguished in the present measurements and are related to the effective lifetime by

$$
\frac{1}{T_{1,\mathrm{eff}}} = \frac{1}{T_1} + \frac{1}{T_D}.
$$

The spin properties of this sample, including its Hahn-echo coherence time and effective lifetime, are presented in the Supplementary Note~2.
These coherence times and the millisecond-scale effective lifetime provide sufficient timescales for microwave-driven electron–nuclear polarization transfer, as demonstrated below.

\subsection{$^{13}$C hyperpolarization using NOVEL}

\begin{figure*}[t]
\centering
\includegraphics[width=0.8\linewidth]{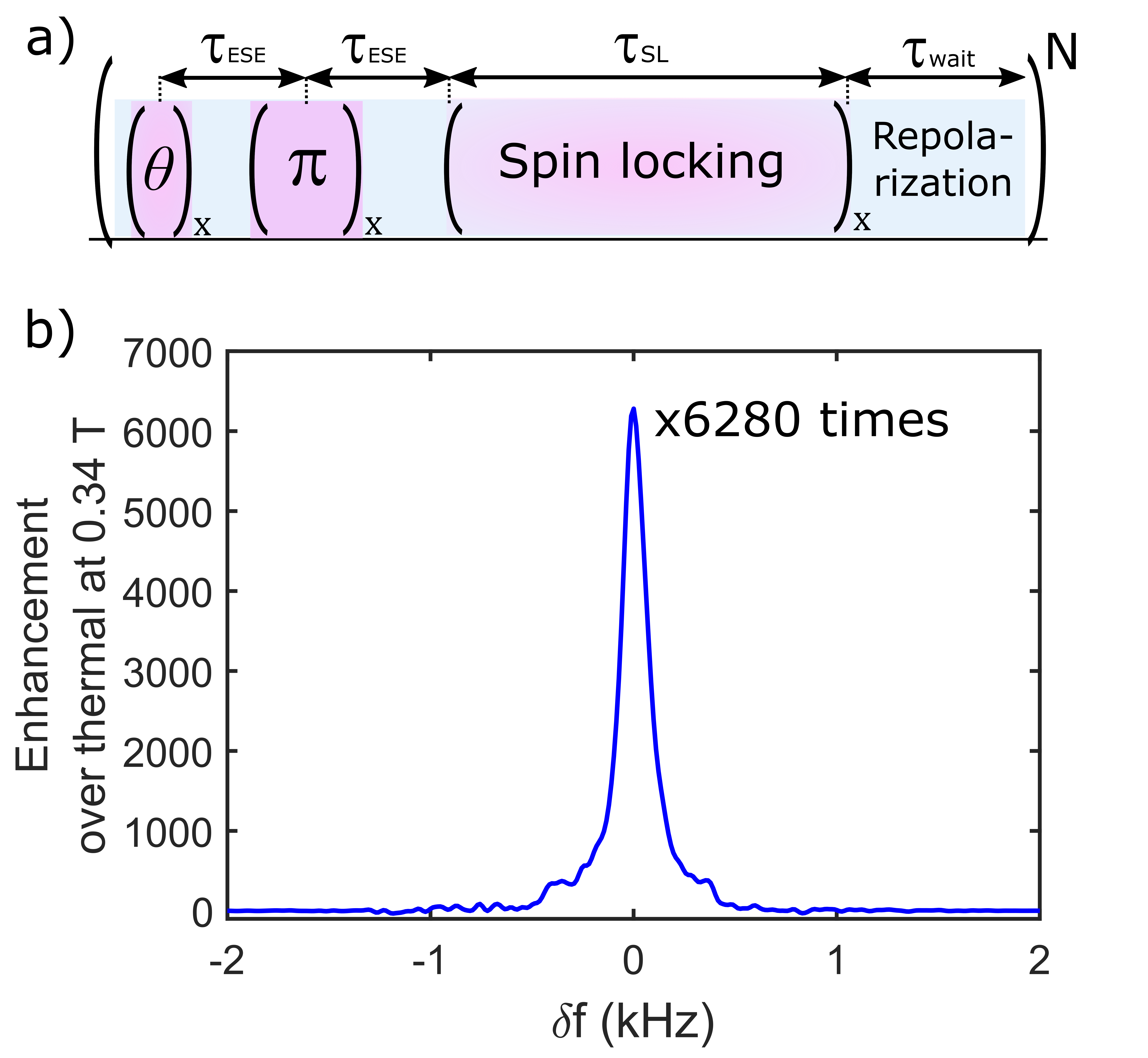}
    \caption{Nuclear spin hyperpolarization using the $V^{0}({}^{5}A_{2})$ state.
(a) Spin-2-adapted NOVEL pulse sequence. The Hahn-echo preparation block begins with a pulse of rotation angle $\theta \approx 0.13\pi$, corresponding to the experimentally determined optimum, followed by a free-evolution interval $\tau_{\mathrm{ESE}}$ and a $\pi$ refocusing pulse. A second interval $\tau_{\mathrm{ESE}}$ follows the refocusing pulse, after which the spin-locking pulse of duration $\tau_{\mathrm{SL}}$ is applied. The spin-lock amplitude is adjusted to match the electron Rabi frequency to the $^{13}\mathrm{C}$ Larmor frequency, thereby satisfying the Hartmann--Hahn matching condition. After spin locking, a waiting period $\tau_{\mathrm{wait}}$ allows the $^{5}A_2$ state to repolarize efficiently before the next cycle. The sequence is repeated for 40 minutes under continuous laser illumination at 405~nm. The measurements were performed with $\tau_{\mathrm{ESE}}=6~\mu\mathrm{s}$, $\tau_{\mathrm{SL}}=50~\mu\mathrm{s}$, and $\tau_{\mathrm{wait}}=0.94~\mathrm{ms}$. (b) Hyperpolarized $^{13}\mathrm{C}$ NMR signal,
showing a 6280-fold enhancement over the thermal-equilibrium
signal at the polarization field of $0.34~\mathrm{T}$. The signal was accumulated over eight repetitions.}
    \label{fig:fig3}
\end{figure*}

We next investigated the potential of the $V^{0}({}^{5}A_{2})$ state for ${}^{13}$C nuclear hyperpolarization in diamond. Several microwave-driven methods have been developed to transfer electron spin polarization to nuclear spins. PulsePol, for example, is designed to tolerate microwave detuning and pulse errors and has been applied to ${}^{13}$C hyperpolarization using NV centers in micro- and nanodiamonds \cite{Schwartz2018PulsePol,Blinder_hyperpol}. Here, we employed NOVEL (Nuclear Orientation Via Electron Spin Locking), an established electron--nuclear polarization-transfer technique that has also been used in a single-crystal diamond \cite{Henstra1988NOVEL,Reynhardt1998DiamondNOVEL}. In NOVEL, the electron spin Rabi frequency during the spin-lock pulse is matched to the ${}^{13}$C nuclear Larmor frequency, satisfying the Hartmann--Hahn condition~\cite{Hartmann_Hahn} and enabling resonant electron--nuclear flip-flop transitions.

The weak spectral anisotropy of the $V^{0}({}^{5}A_{2})$ state, quantified in Section~2.1, makes NOVEL a suitable choice for the present experiments, as the small frequency spread favors more uniform microwave excitation, spin locking, and Hartmann--Hahn matching across the ensemble. In the conventional NV-based NOVEL sequence, a $(\pi/2)_x$ preparation pulse is followed directly by the spin-lock pulse \cite{Scheuer2016}. This preparation is not optimal for the multilevel $S = 2$ manifold of the $^5A_2$ state. Instead, we use an initial pulse with a rotation angle $\theta \approx 0.13\pi$, corresponding to the experimentally determined optimum (see Section~2.1 and Figure~1c). This pulse initiates the evolution of the transverse magnetization under the $^5A_2$ spin Hamiltonian, including the fourth-order zero-field-splitting interaction. We therefore introduced a preparation block, $(\theta)_x - \tau_{\mathrm{ESE}} - \pi_x - \tau_{\mathrm{ESE}}$, before spin locking. The refocusing pulse compensates for static inhomogeneous dephasing, while the evolution under the spin Hamiltonian leads to a buildup of transverse magnetization. The preparation-block delay was set to $\tau_{\mathrm{ESE}}=6~\mu\mathrm{s}$, based on the optimization of the transverse magnetization at the beginning of the spin-lock period. The spin-lock duration was set to $\tau_{\mathrm{SL}}=50~\mu\mathrm{s}$. The waiting time was optimized to $\tau_{\mathrm{wait}}=0.94~\mathrm{ms}$ to ensure efficient repolarization of the $^{5}A_2$ state. The evolution of the transverse magnetization following the preparation pulse is presented in Supplementary Figure~S2. The pulse sequence was repeated for 40 min to accumulate nuclear
polarization, corresponding to the saturation of the polarization
buildup curve (see Supplementary Fig.~S10).

The efficiency of $^{13}$C hyperpolarization using the NOVEL sequence depends on the coherence properties of the $^{5}A_{2}$ excited state. In particular, coherent electron--nuclear flip-flop processes require the preservation of a well-defined electron spin polarization during the spin-locking period, which defines the effective interaction window for polarization transfer. The relaxation of the electron spin causes its polarization in the dressed-state basis to decay, reducing the polarization available for transfer and consequently lowering the transfer efficiency.

The spin-lock duration, $\tau_{\mathrm{SL}}$, was optimized to maximize the hyperpolarization efficiency. As shown in Supplementary Fig.~S9, the hyperpolarized $^{13}\mathrm{C}$ NMR signal initially increased with increasing $\tau_{\mathrm{SL}}$ and gradually saturated on a timescale of approximately $50~\mu\mathrm{s}$. The continued increase for durations exceeding $2\times T_{2,\mathrm{Hahn}}$ indicates that the transfer dynamics are not directly limited by the Hahn-echo coherence time. The observed saturation may reflect limitations arising from finite rotating-frame coherence, depletion of accessible nuclear spins, or the distribution of spin-coupling strengths.


The overall efficiency of ${}^{13}\mathrm{C}$ hyperpolarization depends not only on the electron--nuclear polarization-transfer efficiency but also on the lifetime of the nuclear polarization, characterized by the ${}^{13}\mathrm{C}$ spin-lattice relaxation time $T_1$. A longer $T_1$ allows polarization to accumulate over repeated transfer cycles and facilitates its redistribution through the nuclear spin network via spin diffusion. The polarization buildup is governed by the balance between continuous polarization transfer and nuclear relaxation, eventually approaching a quasi-steady state. The time-dependent buildup of the hyperpolarized $^{13}\mathrm{C}$ NMR signal is shown in Supplementary Fig.~S10.

Hyperpolarization was performed at $0.34~\mathrm{T}$ under continuous optical excitation with a 405~nm laser at 436~mW to sustain population of the ${}^{5}A_2$ excited state during NOVEL-based polarization transfer. All DNP measurements used the sample with natural ${}^{13}\mathrm{C}$ abundance, and the polarization protocol was repeated for 40~min. After polarization, the magnetic field was increased to $1~\mathrm{T}$ within 17~s for NMR detection, retaining most of the nuclear polarization. The $^{13}\mathrm{C}$ nuclear spin-lattice relaxation time
was measured to be $T_1=16.7~\mathrm{min}$ at 1~T
(see Supplementary Section~2.2). The detection field of $1~\mathrm{T}$ was chosen to match the ${}^{13}\mathrm{C}$ Larmor frequency to the operating frequency of the NMR detection system (10.7 MHz).  

After optimizing the polarization-transfer parameters, we obtained a hyperpolarized $^{13}$C NMR signal corresponding to an enhancement of 6280$\pm$200 relative to the thermal equilibrium polarization at $0.34~\mathrm{T}$ (Figure~\ref{fig:fig3}). This corresponds to an estimated absolute polarization of 0.180(5)\%, defined as $p_{^{13}\mathrm{C}}=\frac{N_{\uparrow}-N_{\downarrow}}{N_{\uparrow}+N_{\downarrow}}$, where $N_{\uparrow}$ and $N_{\downarrow}$ are the populations of the two Zeeman spin states of the $^{13}$C nucleus. The protocol used for obtaining the absolute polarization and enhancement factor is described in Methods, section~\ref{sec:methods_NMR}.

\section{Discussion}

The combination of weak spectral anisotropy and room-temperature optical spin polarization makes the $V^{0}({}^{5}A_{2})$ state a promising candidate for DNP in diamond. Compared with established room-temperature optically polarizable defects, whose larger zero-field splittings produce broader orientation-dependent resonance manifolds~\cite{Doherty2013,Green2017,Balasubramanian2019,Foglszinger2026}, its small residual splitting limits the orientation-dependent spread of electron-spin transition frequencies. This could improve the uniformity of microwave excitation and Hartmann--Hahn matching in randomly oriented particles~\cite{Blinder_hyperpol,Ajoy2018}. The present results demonstrate $^{13}\mathrm{C}$ hyperpolarization in bulk single-crystal diamond and highlight the potential advantage of weak spectral anisotropy for polarization transfer in orientationally disordered systems. Optically generated quintet states have also been explored
for nuclear polarization transfer in other material systems. For example, Bayliss \textit{et al.} demonstrated spin-lock-mediated polarization transfer from a photoexcited quintet state to nearby nuclear spins under Hartmann-Hahn matching in disordered ensembles~\cite{Other_quintet_NOVEL}. However, the spin quintet investigated  by Bayliss \textit{et al.} exhibits a stronger spin  anisotropy, as evidenced by a  distinguishable Pake pattern in EPR. Such anisotropy reduces the fraction of defects meeting the Hartmann-Hahn condition, making polarization transfer overall more  challenging. 


The intensity of the room-temperature $V^{0}({}^{5}A_{2})$ signal depends on the orientation of the crystal relative to the external magnetic field (see Supplementary Fig.~S1 for simulated spectra at different crystal orientations). The separation between the EPR transitions varies slightly with orientation. When the residual splitting is smaller, the emissive and absorptive components overlap more strongly and partially cancel, reducing the net signal. Conversely, when the splitting is slightly larger, this overlap is reduced and the observed signal increases. Theoretical simulations predicted the strongest signal for a magnetic field oriented close to the $\langle 100\rangle$ direction. This orientation was therefore chosen for the experiments to maximize the signal.  
The weak orientation dependence of the effective spin Hamiltonian offers a practical advantage for powders: the NOVEL sequence optimized for an aligned single crystal may also be applicable without requiring additional pulse-sequence engineering to compensate for large orientation-dependent resonance offsets. Powder simulations predict that the peak transferable polarization is reduced by a factor of approximately 3.4 relative to the aligned case, albeit with an increased optimal $\tau_{ESE}$ (see Supplementary Note~1.5 for details). This reduction is relatively modest compared with NV-based hyperpolarization, where the microwave excitation bandwidth addresses only approximately 4\% of all NV centers in diamond powders, corresponding to a 25-fold reduction in the number of addressed centers, even when advanced microwave sequences are used to improve robustness to resonance detunings~\cite{Blinder_hyperpol}. This highlights the potential advantage of the
$V^0({}^{5}A_2)$ state for hyperpolarization in randomly oriented particles.

Efficient DNP requires both a sufficiently low spectral anisotropy and electron-spin polarization that persists long enough for transfer. In the natural abundance ${}^{13}\mathrm{C}$ sample used for hyperpolarization, the $V^0(^5A_2)$ state exhibited $T_2^*=3.7~\mu\mathrm{s}$, $T_{2,\mathrm{Hahn}}=18.4~\mu\mathrm{s}$, and an effective lifetime of $0.6~\mathrm{ms}$. The measured $T_2^*$ exceeds values reported for high quality NV ensembles in natural abundance diamond~\cite{Blinder2024Reducing}. 
Together, these properties support the use
of the $V^{0}({}^{5}A_{2})$ state as a candidate for electron-nuclear polarization transfer. The long $T_2^*$ may also motivate future studies of DC sensing based on free induction decay,  but sensing performance is outside the scope of this work.

Beyond these coherence and relaxation properties, the effective spin polarization provides an important parameter for assessing the potential of the $V^{0}({}^{5}A_{2})$ state for DNP. Assuming that the $V^{0}({}^{5}A_{2})$ state is populated through
optical excitation and subsequent ionization of $V^{-}$ centers,
comparison of their pulsed-EPR echo signals measured under
identical experimental conditions yields a conditional lower
bound on the spin-order weight of $|w|\geq0.019$
(see Supplementary Fig.~S5
and Supplementary Note~1.8).
This estimate assumes complete conversion of the available
$V^{-}$ precursor population; incomplete conversion would
imply a higher spin-order weight in the generated quintet ensemble.


Several challenges remain in extending this approach to diamond powders and nanodiamonds. The dependence of the hyperpolarized $^{13}\mathrm{C}$ NMR signal on the excitation power exhibits a tendency toward saturation at higher laser powers (see Supplementary Fig.~S8), suggesting that increasing the optical excitation does not necessarily lead to a proportional increase in hyperpolarization efficiency. This behavior may reflect competing processes, including unwanted defect charge-state conversion and sample heating under intense illumination~\cite{Duan2019heating,Isberg2006,Aslam2013ionization}, although their respective contributions remain to be established. In powders and nanodiamonds, surface defects~\cite{Surface_noise}
and light scattering~\cite{Blinder_hyperpol} may further affect excitation and spin coherence, while spectral overlap with P1-centers and dangling-bond signals may complicate selective microwave control. The nitrogen donor concentration will therefore require careful optimization. Although suitable charge-state control may be necessary if the quintet is populated through an ionization-mediated pathway involving $V^{-}$, this does not necessarily require substitutional nitrogen (P1 centres), as other donor species or charge-control strategies could be used. This could allow the use of diamond with very low nitrogen concentrations, reducing paramagnetic broadening and potentially limiting nuclear spin relaxation~\cite{vanWyk1997}.

Several strategies may further improve hyperpolarization efficiency. Optical excitation wavelength and pulse timing could be
optimized to maximize quintet-state polarization while minimizing
heating and unwanted charge conversion. The observed dependence
of hyperpolarization efficiency on the excitation wavelength (see Supplementary Figure~S7) suggests that excitation in UV range, particularly at higher laser powers, may offer further opportunities to improve hyperpolarization efficiency. Microwave optimization could include alternative Hartmann--Hahn protocols, such as adiabatic or amplitude-modulated sequences~\cite{Hed93,Kol95}, and further refinement of the preparation block preceding spin locking. Further improvements in polarization transfer may be possible by exploring alternative spin-locking schemes, such as magic-angle spin-locking sequences, which may allow Hartmann-Hahn matching to be combined with partial suppression of unwanted spin interactions within the electron spin bath \cite{javedMagicNOVELSuppressingElectron2025,korzeczekPHIPSequencesDipolar2026a}. Such approaches could be particularly useful at high defect densities, where electron-electron interactions may limit polarization-transfer efficiency, and offer additional flexibility for optimizing the transfer process.
Finally, tailoring the $^{13}\mathrm{C}$ enrichment level may help optimize polarization transfer and nuclear spin diffusion~\cite{Mind_13C_NDs}. Core--shell nanodiamonds may offer an additional route to engineering the nuclear spin environment~\cite{Mind_core_shell}.


\section{Conclusion}

We have characterized the optically polarizable $V^{0}({}^{5}A_{2})$ state of diamond by pulsed EPR and demonstrated its application to room-temperature $^{13}\mathrm{C}$ nuclear hyperpolarization. In the absence of strain, the cubic symmetry suppresses conventional second-order zero-field splitting, while Hahn-echo modulation reveals a small fourth-order parameter, $|a|/(2\pi)=16.2~\mathrm{kHz}$. In diamond with natural $^{13}\mathrm{C}$ abundance, we measured $T_2^*\approx3.7~\mu\mathrm{s}$, a Hahn-echo coherence time $T_{2,\mathrm{Hahn}}\approx18~\mu\mathrm{s}$, and an effective lifetime $T_{1,\mathrm{eff}} \approx 0.6~\mathrm{ms}$. By adapting the NOVEL polarization-transfer sequence to the spin-2 manifold, we achieved a $^{13}\mathrm{C}$ NMR signal enhancement of 6280$\pm$200 at $0.34~\mathrm{T}$, corresponding to an estimated absolute polarization of about $0.18\%$.

These results establish the $V^{0}({}^{5}A_{2})$ state as a promising platform for room-temperature nuclear hyperpolarization and demonstrate the potential of higher-spin optically polarizable defects as an alternative route to dynamic nuclear polarization. While the present demonstration was performed in bulk single-crystal diamond, extending this approach to diamond powders and nanodiamonds could broaden its applicability to nanoscale hyperpolarization and sensing.

\section{Methods}

\subsection{Diamond samples}

Two single-crystal diamond samples were investigated. The first sample was a $(100)$-oriented plate obtained from a $99.995\%$ $^{12}\mathrm{C}$-enriched HPHT (high-pressure, high-temperature) crystal by laser slicing and polishing. The original crystal was synthesized by the temperature-gradient method at $5.5\,\mathrm{GPa}$ and $1350\,^{\circ}\mathrm{C}$ using a Co--Fe--Ti solvent and a $^{12}\mathrm{C}$-enriched carbon source prepared by pyrolysis of $99.999\%$ $^{12}\mathrm{C}$-enriched methane. The plate was irradiated with $10~\mathrm{MeV}$ electrons at a fluence of $1\times10^{17}~\mathrm{cm}^{-2}$ at $800~^{\circ}\mathrm{C}$ at the Leibniz Institute of Surface Engineering, Leipzig, Germany. The substitutional nitrogen concentration was estimated from continuous-wave EPR to be $1.4~\mathrm{ppm}$. This value represents an ensemble-average concentration because the P1 distribution was spatially inhomogeneous across the crystal.

The second sample was a single-crystal, optical-grade CVD diamond with natural $^{13}\mathrm{C}$ abundance, supplied by Element Six. The crystal was irradiated with $2~\mathrm{MeV}$ electrons at the National Institutes for Quantum Science and Technology (QST), Japan, to a fluence of $2\times10^{17}~\mathrm{cm}^{-2}$. This sample was used for the $^{13}$C hyperpolarization experiments.

\subsection{EPR measurements}
\label{Methods_EPR}

Pulsed EPR measurements were performed at room temperature using an X-band Bruker Elexsys E580 spectrometer operating at $9$--$10~\mathrm{GHz}$. Continuous-wave EPR measurements were performed using an ER-4122-SHQE resonator. The pulsed-EPR spectrum and the measurements of $T_2^*$, $T_2$, and $T_{1,eff}$ were acquired using a FlexLine ER-4118X-MD5 resonator driven by a traveling-wave-tube (TWT) amplifier (model 117, Applied Systems Engineering, Inc.). The pulsed-EPR measurements were performed at a microwave frequency of $9.59~\mathrm{GHz}$.

The EPR spectra in Figure 1a were simulated using the EasySpin
toolbox in MATLAB, based on the spin Hamiltonian given in
Eq.~(1), with the magnetic field aligned along the
$\langle100\rangle$ crystal direction. The spin-sublevel
populations were assumed to be those shown in Figure~1b.
The simulations assumed a Lorentzian lineshape, with the
linewidth specified in EasySpin as the full width at half
maximum (FWHM). The resulting Lorentzian FWHM linewidth was
$0.001523$~mT. A second simulation was performed using a
linewidth 20 times smaller ($0.000076$~mT) to resolve the
individual transitions. The spectra were normalized to its maximum amplitude for visualization.

The magnetic-field orientation relative to the crystallographic axes was adjusted using the electron paramagnetic resonance (EPR) spectrum of substitutional nitrogen defects (P1 centers) as an alignment reference. For a magnetic field aligned along $\langle100\rangle$, the four magnetically inequivalent Jahn--Teller orientations of the P1 centers become equivalent, causing their hyperfine patterns to overlap. The sample orientation was therefore adjusted to obtain the corresponding coalescence of the P1 hyperfine features.

Optical excitation was provided by a continuous-wave $405~\mathrm{nm}$ MDL-III-405-500 laser (CNI Laser, China; nominal maximum output power of $500~\mathrm{mW}$). The laser was used to populate the optically excited $V^{0}({}^{5}A_{2})$ state during the EPR, coherence, and lifetime measurements. For the Hahn-echo measurements used to determine $T_2$ times and extract the fourth-order zero-field-splitting parameter $a$, optical excitation was applied in pulsed mode using $100~\mu\mathrm{s}$ polarization pulses. Each microwave sequence followed an optical-polarization pulse, after which the laser was switched off during the microwave manipulation and free-evolution periods to avoid optical repumping or photoinduced perturbation of the coherence dynamics.

The inhomogeneous dephasing time $T_2^*$ was determined from
free-induction-decay (FID) measurements. The Hahn-echo coherence
time was obtained from the echo-envelope decay as described in
Section~\ref{sec:methods_Hahn_echo_fit}. The effective lifetime
$T_{1,\mathrm{eff}}$ was determined by fitting the time-dependent
EPR signal following optical excitation with a single-exponential
decay function, $f(t)=A\exp\left[-t/T_{1,\mathrm{eff}}\right]$,
where $A$ is the amplitude. The measurements were performed with
the magnetic field aligned approximately along the
$\langle 100\rangle$ direction, where the signal intensity was
maximal.

\subsection{Fitting of Hahn-echo and FID measurements}\label{sec:methods_Hahn_echo_fit}

With the strain description from the Supplementary Note~1.3, for the fitted function with strain parameters $D$ (average) and $\Gamma_D$ (Lorentzian half-width) we use
\begin{align}
\label{eq:fullT2fit}
f(t)
={}&
A\exp\big(-t/b\big)
\Big[
3\exp(-\Gamma_D t)\,\sin\big((a-D)t\big)  \\
&\qquad  +
\exp(-3\Gamma_D t)\,\sin\big((a/2+3D)t\big)
\Big], \nonumber
\end{align}
which is derived in the Supplementary Note~1.7, which also includes a more detailed analysis of the sensitivity of fit results on model choice.

Here, $T_{2,a}= (1/b+\Gamma_D)^{-1}$ describes the overall $T_2$ lifetime of the dominant frequency component $(a-D)$. The simpler model from \eqref{eq:echo_modulation} is recovered for $D=0$, $\Gamma_D=0$ and $b=T_2$.

The isotopically purified HPHT-grown $^{12}\mathrm{C}$ sample exhibits relatively low strain, and its Hahn-echo data are therefore well described by the simpler strain-free model.
In contrast, the natural-abundance $^{13}\mathrm{C}$ sample shows a more pronounced strain contribution, which is accounted for explicitly in the fitting model.

For the HPHT-grown $^{12}\mathrm{C}$ sample, the simpler model yields the fit parameters
\begin{align*}
|a|/(2\pi) &= 16.2~\mathrm{kHz},\\
T_2 &= 65\,\mu\mathrm{s},
\end{align*}
while the fit including strain yields
\begin{align*}
|a|/(2\pi) &= 16.1~\mathrm{kHz}, \\
b &= 93.5\,\mu\mathrm{s}, \\
D/(2\pi) &= -0.09~\mathrm{kHz} \times a/|a|, \\
\Gamma_D/(2\pi) &= 0.73~\mathrm{kHz}, \\
\implies T_{2,a} &= (b^{-1}+ \Gamma_D)^{-1}
= 65.4~\mu\mathrm{s}.
\end{align*}

The data constrain the frequency $a-D$ tightly, whereas the values of $a$ obtained from the two models differ by approximately $0.1~\mathrm{kHz}$ due to the strain-induced shift. Since the sign of this shift changes when a Gaussian strain distribution is assumed instead (see Supplementary Note~
1.7), we use the result from the simpler model as our central estimate, while the strain-aware model informs the uncertainty in $a$.

Applying the strain-aware model to the Hahn-echo results of the CVD-grown natural-abundance $^{13}\mathrm{C}$ sample, we first note that the contribution from the $(a/2+3D)$ frequency component nearly vanishes, such that
only the frequency $(a-D)$ is constrained by the fit.
We therefore fix $|a|/(2\pi) = 16.2\,\mathrm{kHz}$, based
on the result obtained for the $^{12}\mathrm{C}$ sample.
This yields
\begin{align*}
b &= 26.3~\mu\mathrm{s}, \\
D/(2\pi) &= -1.83~\mathrm{kHz} \times a/|a|, \\
\Gamma_D/(2\pi) &= 2.58~\mathrm{kHz}, \\
\implies T_{2,a} &= (b^{-1}+ \Gamma_D)^{-1}
= 18.4~\mu\mathrm{s}.
\end{align*}

Here, the sign of the strain, together with the short lifetimes, suppresses the signal contribution from the $|(a/2+3D)/(2\pi)|\approx 2.6~\mathrm{kHz}$ frequency component. We therefore estimate the overall Hahn-echo coherence time as $T_{2,\mathrm{Hahn}}=T_{2,a}$.

The FID fitting functions were derived from Eq.~\eqref{eq:fullT2fit}, with the exponential decoherence term $\exp(-t/b)$ replaced by an exponential or stretched-exponential decay to describe the inhomogeneous dephasing. The full oscillatory terms were retained to account for the coherent evolution over the entire free-evolution time range. Since the FID measurements were performed off resonance, an additional cosine modulation accounting for the resonance detuning was included.

For the natural-abundance $^{13}\mathrm{C}$ diamond sample, the
strain-dependent contributions were retained, yielding the fitting
function
\begin{equation}
\begin{aligned}
S_{\mathrm{FID}}^{(^{13}\mathrm{C})}(t) ={}&
A_{13}
\exp\left[-\left(\frac{t}{T_2^*}\right)^n\right]
\\
&\times
\Bigg[
3e^{-\Gamma_D t}\sin\left((a-D)t\right)
\\
&\qquad+
e^{-3\Gamma_D t}
\sin\left(\left(\frac{a}{2}+3D\right)t\right)
\Bigg]
\\
&\times
\cos\left[\Delta\omega(t-t_0)\right].
\end{aligned}
\label{eq:FID_fit_13C}
\end{equation}
where $t$ denotes the free-evolution time of the FID, $A$ is
the amplitude scaling factor, $n$ is the stretching exponent,
$\Delta\omega$ is the angular-frequency detuning from resonance,
and $t_0$ accounts for a time offset. The parameters $a$, $D$,
and $\Gamma_D$ were fixed to the values obtained from the
strain-aware Hahn-echo fit, while the additional inhomogeneous
dephasing time $T_2^*$ and the stretching exponent $n$ were
determined from the FID fit, yielding
$T_2^*=3.7~\mu\mathrm{s}$ and $n\approx 1.7$.

For the isotopically purified $^{12}\mathrm{C}$ diamond sample,
the strain-free model was used, corresponding to $D=0$ and
$\Gamma_D=0$. In this case, retaining the full oscillatory terms
yields the fitting function
\begin{equation}
\begin{aligned}
S_{\mathrm{FID}}^{(^{12}\mathrm{C})}(t)
={}& A_{12}
\exp\left(-\frac{t}{T_2^*}\right)
\\
&\times
\left[
3\sin(at)+\sin\left(\frac{at}{2}\right)
\right]
\\
&\times
\cos\left[\Delta\omega(t-t_0)\right].
\end{aligned}
\label{eq:FID_fit_12C}
\end{equation}
Here, $T_2^*$ is the
effective FID decay time, yielding $T_2^*=8.4~\mu\mathrm{s}$.

\subsection{$^{13}$C hyperpolarization}

The $^{13}\mathrm{C}$ hyperpolarization experiments were performed at room temperature using the combined EPR--NMR platform and a pulsed-ENDOR EN-4118X-MD4 resonator. Polarization transfer was carried out at a magnetic field of $0.34~\mathrm{T}$ using a modified nuclear orientation via electron spin locking (NOVEL) sequence adapted to the multilevel $S=2$ structure of the $V^{0}({}^{5}A_{2})$ state. The microwave preparation and spin-lock pulses were optimized experimentally to maximize electron-to-nuclear polarization transfer. The pulse sequences shown in Fig.~3 were implemented using the Bruker SpinJet arbitrary waveform generator (AWG).

To overcome the duty-cycle limitations of the TWT amplifier, a $40~\mathrm{W}$ continuous-wave solid-state microwave amplifier (model 40S6G18B, $6$--$18~\mathrm{GHz}$; AR Deutschland GmbH) was used for the hyperpolarization experiments. The optically populated $V^{0}({}^{5}A_{2})$ state was maintained under continuous illumination with the $405~\mathrm{nm}$ laser described above during the repeated NOVEL polarization-transfer cycles. The polarization field was subsequently increased to $1~\mathrm{T}$ within $17~\mathrm{s}$ for NMR detection. The dependence of the hyperpolarized signal on the spin-lock duration and the polarization-buildup behavior were measured under the same experimental conditions.

\subsection{NMR detection}
\label{sec:methods_NMR}
Hyperpolarized $^{13}$C NMR signals were detected in situ using the radio-frequency (RF) coil of the pulsed-ENDOR resonator. An external tank circuit was added for tuning and impedance matching. The detection system consisted of a KEA2 console (Magritek GmbH) and a $500~\mathrm{W}$ RF amplifier (BT00500-ALPHA-SA, Tomco Technologies). At a detection field of $1~\mathrm{T}$, the $^{13}$C resonance frequency was $10.7~\mathrm{MHz}$.

The hyperpolarized signal enhancement was estimated by comparing the measured hyperpolarized signal with the calculated thermal-equilibrium $^{13}\mathrm{C}$ NMR signal at the polarization field. For calculating the thermal-equilibrium signal, we employed the $^1$H signal of a reference water sample measured at the same Larmor frequency, following the procedure described in our previous work~\cite{Blinder_hyperpol}. The uncertainty on the enhancement factor ($\pm 3\%$) is determined by the uncertainties on the weights of the reference and diamond samples ($\pm 2\%$ each). The absolute polarization level was obtained by multiplying the enhancement factor by the calculated Boltzmann polarization at the polarization field. The confidence interval is determined by the uncertainty on the enhancement value (also $\pm3\%$). For the measurement shown in Figure~\ref{fig:fig3}, the hyperpolarized signal was accumulated over eight repetitions.

\section{Data Availability}

The data supporting the findings of this study are available
from the corresponding author upon reasonable request.

\section{Code Availability}

The code used for the simulations and data analysis is available
from the corresponding author upon reasonable request.



\section{Funding}

This work was supported by the ERC Synergy grant HyperQ (grant No. 856432); the BMFTR projects QuE-MRT (grant No. 13N16447), QMED2-PHIP-NMR (grant No. 03ZU2110CB), QMED2-EPR (grant No. 03ZU2110DB), EXTRASENS, and DIAQNOS (grant No. 13N16463); the Deutsche Forschungsgemeinschaft (DFG) through projects 386028944, 387073854, 445243414, 491245864, 499424854, 532771161, and 546850640; the joint DFG/JST ASPIRE program (project No. 554644981); the EU projects C-QuENS (grant No. 101135359), SPINUS (grant No. 101135699), RESQ (grant No. 101297341), QCIRCLE (grant No. 101059999), and FLORIN (grant No. 101086142); as well as IQST and the Carl Zeiss Foundation.

\section{Acknowledgements}
During the preparation of this manuscript, we became aware of an independent study by Smith et al. on the $V^0(^{5}A_2)$ state. They identify the optically generated spin alignment as a rank-4 spin hexadecapole and investigate its associated spin dynamics and higher-order zero-field splitting. Their reported value of the parameter $|a|$ is in good agreement with our measurement, and they additionally determine its sign to be positive. We thank the authors for coordinating the simultaneous posting of our manuscripts.

\section{Author Contributions}

Y.M. conceived the experiments, performed the measurements, analyzed the data, and wrote the manuscript. M.K. performed the theoretical calculations and modelling and contributed to manuscript writing. R.B. contributed to the measurements, manuscript writing, and supervision. S.O. and W.K. performed the diamond irradiation. J.I. contributed to the conceptualization of the work, participated in scientific discussions, and provided the diamond sample. H.T. and Y.K. synthesized the isotopically enriched $^{12}\mathrm{C}$ diamond sample. L.K. contributed to the optical setup and illumination methodology. M.B.P. and F.J. supervised the work. All authors discussed the results and commented on the manuscript.

\section{Competing Interests}

The authors declare no competing interests.

\bibliographystyle{unsrt}
\bibliography{references}

\end{document}


\maketitle
\begin{center}
    \large\bfseries Supplementary Information
\end{center}
\vspace{0.5em}

\begin{center}
\small
$^{1}$ Institute for Quantum Optics, Ulm University, Ulm, Germany\\
$^{2}$ Institute of Theoretical Physics, Ulm University, Ulm, Germany\\
$^{3}$ Takasaki Institute for Advanced Quantum Science, National Institutes for Quantum Science and Technology (QST), Takasaki, Gunma, Japan\\
$^{4}$ Leibniz Institute of Surface Engineering, Leipzig, Germany\\
$^{5}$ Advanced Materials Laboratory, Sumitomo Electric Industries Ltd., Itami, Hyogo, Japan\\
$^{6}$ Institute of Pure and Applied Sciences, University of Tsukuba, Tsukuba, Ibaraki, Japan\\
$^{7}$ Centre for Integrated Quantum Science and Technology (IQST), Ulm, Germany
$^{*}$ Corresponding author: yuliya.mindarava@uni-ulm.de
\end{center}

\section*{Contents}
\begin{enumerate}
    \item Spin-dynamics model of the optically polarized quintet
    \item Spin properties of the isotopically purified $^{12}\mathrm{C}$ diamond
    \item Optimization of nuclear hyperpolarization
    \item $^{13}\mathrm{C}$ spin-relaxation time at 1~T
\end{enumerate}

\section{Spin-dynamics model of the optically polarized quintet}

\subsection{Fourth-order spin Hamiltonian}
\label{sec:SI_fourth_order_hamiltonian}

The spin-dynamics analysis considers the $S=2$ electronic manifold of the optically populated $V^{0}({}^{5}A_{2})$ state. Optical-transition pathways are not included in this model. The fourth-order zero-field-splitting interaction for the cubic $T_d$ symmetry is written following the convention used for this defect in earlier EPR work~\cite{Wyk1995}:
\begin{equation}
\frac{\hat{H}_{a}}{\hbar}
=
\frac{a}{6}
\left[
\hat{S}_{x}^{\prime 4}
+
\hat{S}_{y}^{\prime 4}
+
\hat{S}_{z}^{\prime 4}
-
\frac{1}{5}S(S+1)(3S^{2}+3S-1)
\right],
\qquad S=2.
\label{eq:SI_Ha}
\end{equation}
Here, $a$ is expressed as an angular frequency, and
$\hat{S}_{x}^{\prime}$, $\hat{S}_{y}^{\prime}$, and
$\hat{S}_{z}^{\prime}$ are the spin operators defined along the
crystal-frame axes, corresponding to the three $\langle 100\rangle$
crystallographic directions. For a crystallite whose orientation relative to the laboratory frame is specified by Euler angles $(\phi,\theta_{\mathrm{ori}},\chi)$,
\begin{equation}
\hat{S}_{i}^{\prime}=R\hat{S}_{i}R^{\dagger},
\qquad
R(\phi,\theta_{\mathrm{ori}},\chi)
=
\exp(-i\phi\hat{S}_{z})
\exp(-i\theta_{\mathrm{ori}}\hat{S}_{y})
\exp(-i\chi\hat{S}_{z}).
\label{eq:SI_rotation}
\end{equation}
Here, $\hat{S}_{x}$, $\hat{S}_{y}$, and $\hat{S}_{z}$ are the spin
operators defined in the laboratory frame, with the $z$ axis
conventionally aligned with the external magnetic field.

In the high-field limit, $\gamma_{e}B_{0}\gg |a|$, the rotating-wave approximation retains the component of $\hat{H}_{a}$ that is diagonal in the laboratory-frame Zeeman basis, $\hat{S}_{z}\lvert m\rangle=m\lvert m\rangle$:
\begin{equation}
\hat{H}_{a}^{\mathrm{eff}}
=
\sum_{m=-2}^{2}c_{m}(\theta_{\mathrm{ori}},\chi)\lvert m\rangle\langle m\rvert.
\label{eq:SI_Heff}
\end{equation}
The first Euler angle cancels from the diagonal matrix elements, so the effective spectrum depends only on the direction of $\mathbf{B}_{0}$ in the crystal frame. For the aligned configuration, the Hamiltonian becomes
\begin{equation}
\frac{\hat{H}_a^{\mathrm{eff}}}{\hbar} = a\hat{O}^{(4)}, \text{ for } \theta_{\mathrm{ori}}=0,\chi=0
\label{eq:SI_aligned_levels}
\end{equation}
where we introduce the dimensionless
\begin{equation}
\hat{O}^{(4)}
=
\frac{1}{120}
\left(
35\hat{S}_{z}^{4}
-
155\hat{S}_{z}^{2}
+
72\boldone_{5}
\right)
=
\frac{1}{10}
\operatorname{diag}(1,-4,6,-4,1).
\label{eq:SI_O4}
\end{equation}
\subsection{Orientation dependence of the effective Hamiltonian}
\label{sec:SI_orientation_dependence}

Within the high-field rotating-wave approximation, the orientation dependence of the fourth-order Hamiltonian reduces, after projection onto the laboratory-frame Zeeman basis, to a single scalar factor. The effective Hamiltonian can therefore be written as
\begin{equation}
\hat{H}_{a}^{\mathrm{eff}}(\theta_{\mathrm{ori}},\chi)/\hbar
=
\kappa(\mathbf{b})\,a\,\hat{O}^{(4)},
\label{eq:SI_kappa_Heff}
\end{equation}

Here, $\mathbf{b}=(b_x,b_y,b_z)$ is the unit vector parallel to $\mathbf{B}_{0}$ expressed in the crystal frame. The orientation factor is
\begin{equation}
\kappa(\mathbf{b})
=
\frac{1}{2}
\left[
5\left(b_x^4+b_y^4+b_z^4\right)-3
\right],
\label{eq:SI_kappa}
\end{equation}
and satisfies $-2/3\leq\kappa(\mathbf{b})\leq1$.

For $\mathbf{B}_{0}\parallel\langle100\rangle$, the orientation used in the main measurements, $\kappa=1$. For $\mathbf{B}_{0}\parallel\langle111\rangle$, $\kappa=-2/3$. Orientations satisfying $b_x^4+b_y^4+b_z^4=3/5$ have $\kappa=0$ and therefore show no fourth-order magnetization buildup within this model.

Because $\hat{O}^{(4)}$ is even in $m$, the eigenvalues satisfy $c_m=c_{-m}$ for every crystallite orientation. An ideal transverse $\pi$ pulse exchanges $\lvert m\rangle$ and $\lvert-m\rangle$ while leaving the effective Hamiltonian invariant. The fourth-order evolution is therefore preserved during Hahn-echo refocusing of static inhomogeneous broadening. The symmetry $c_m=c_{-m}$ governs the multilevel echo dynamics, whereas the small magnitude of $|a|$ is responsible for the weak residual spectral anisotropy.

For a fixed crystallite orientation, the adjacent-level splittings are rescaled by $\kappa$:
\begin{equation}
\omega_{a,1}=\kappa a,
\qquad
\omega_{a,2}=\frac{\kappa a}{2}.
\label{eq:SI_kappa_frequencies}
\end{equation}
Thus, orientation changes the overall angular-frequency scale but preserves the two-frequency structure and its $2:1$ ratio. In cyclic-frequency units, the corresponding frequencies are $|\kappa|\,|a|/(2\pi)$ and $|\kappa|\,|a|/(4\pi)$. For the $\langle100\rangle$ orientation used in the main measurements, these reduce in magnitude to $|a|/(2\pi)$ and $|a|/(4\pi)$. The estimated value is
\begin{equation}
\frac{|a|}{2\pi}=16.2\pm0.3~\mathrm{kHz}.
\label{eq:SI_a_value}
\end{equation}

\subsection{The influence of strain}
\label{sec:SI_strain}

To lowest order, the influence of strain can be described by the second-order Hamiltonian
\begin{equation}
    H_D/\hbar = \mathbf{S}' \cdot \mathbf{D} \mathbf{S}'
\end{equation}
with the local strain in the crystal-frame described by the tensor $\mathbf{D}$. With $\mathbf{D}$ traceless, after the rotating-wave-approximation only diagonal terms remain and these can be described by
\begin{equation}\label{eq:SI_strain}
    H_D^{\text{eff}}/\hbar = D ( S_z^2 -2\ \boldone ) = D \operatorname{diag}(2,-1,-2,-1,2),
\end{equation}
with $D=\tfrac{3}{2} \mathbf{b}\cdot\mathbf{D}\mathbf{b}$.
The strain term due to its quadratic nature is also not refocused by the Hahn echo $\pi$ pulse.

For our single crystal description, we assume that $D$ over the ensemble average across the sample is described by a Lorentzian distribution with mean $D$ and half-width $\Gamma_D$.

\subsection{Orientation-dependent EPR spectra of the \texorpdfstring{$V^0$ ($^5A_2$)}{V0 (5A2)} state}

\begin{figure}[htbp]
\centering
\includegraphics[width=0.75\textwidth]{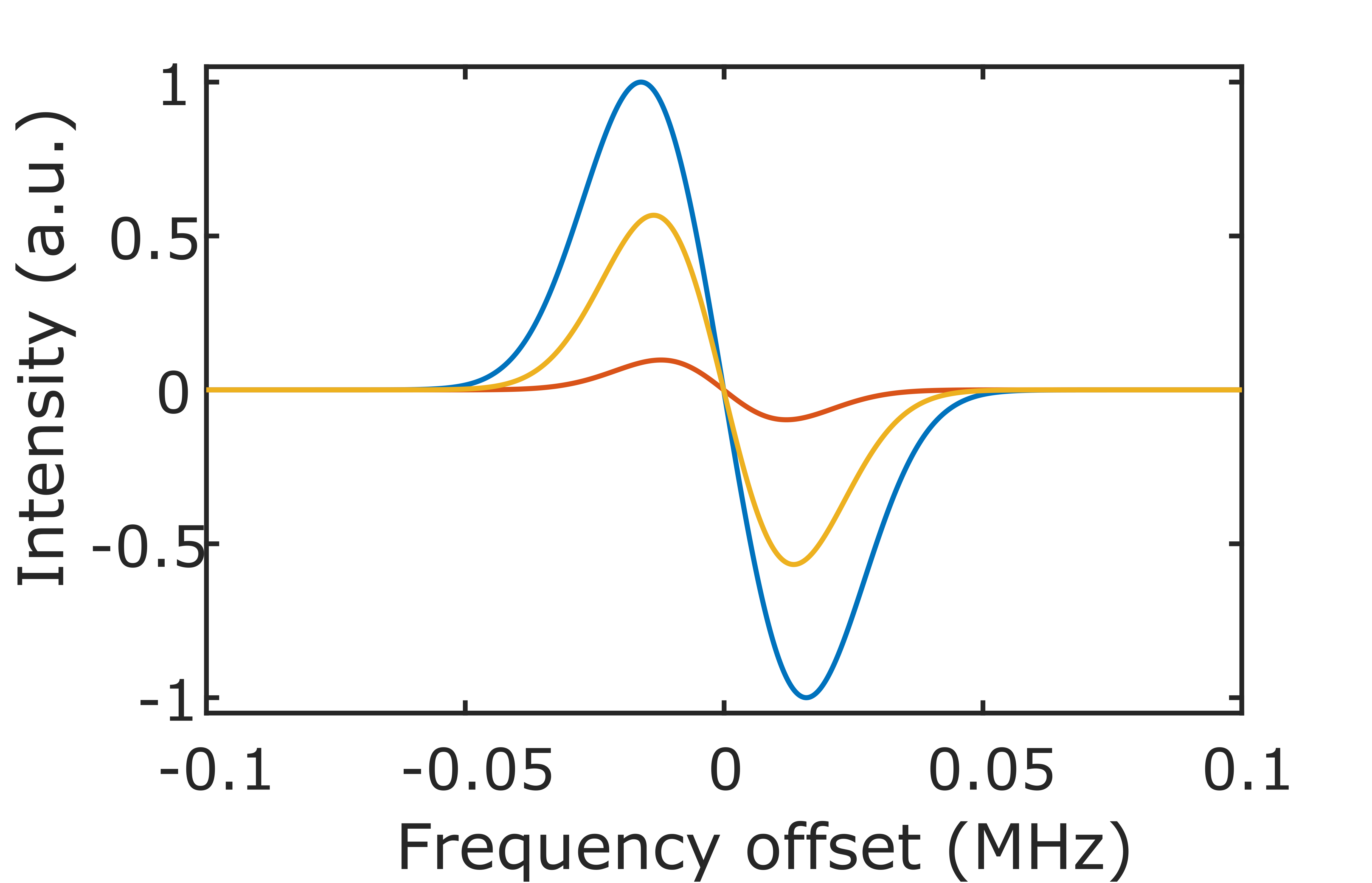}
\caption{
Simulated EPR spectra of the $V^0$ (${}^{5}A_2$) state for three orientations of the defect relative to the magnetic field: $\langle100\rangle$ (blue), $\langle111\rangle$ (yellow), and $\langle110\rangle$ (red). The spectra are plotted as a function of frequency offset relative to the central resonance frequency. The $\langle100\rangle$ orientation exhibits the largest peak amplitude, while the $\langle111\rangle$ and $\langle110\rangle$ orientations show progressively reduced intensities due to the overlap and partial cancellation of transitions with opposite signs. Spectra were simulated using EasySpin in MATLAB with a linewidth of $0.001$~mT and normalized to the maximum amplitude of the $\langle100\rangle$ spectrum.
}
\label{fig:diff_orient}
\end{figure}

To illustrate the effect of crystallographic orientation on the EPR spectrum, we compare simulations for the $\langle100\rangle$, $\langle111\rangle$, and $\langle110\rangle$ orientations (Fig.~\ref{fig:diff_orient}).
The spectra were calculated using the spin-$2$ Hamiltonian described above, with the spin-Hamiltonian parameters determined previously (see Section~\ref{sec:SI_fourth_order_hamiltonian} and \ref{sec:SI_orientation_dependence}). The initial spin-state populations were taken from the $T_2$ decay analysis described in Section~\ref{sec:SI_initial_state_echo}. The spectra were simulated using the EasySpin toolbox in MATLAB. The $\langle100\rangle$ orientation exhibits the largest peak intensity, whereas the $\langle111\rangle$ and $\langle110\rangle$ orientations show reduced amplitudes. 
\FloatBarrier
\subsection{Powder averaging}
\label{sec:SI_powder_averaging}

For an isotropic distribution of crystallite orientations,
\begin{equation}
\langle b_x^4\rangle
=
\langle b_y^4\rangle
=
\langle b_z^4\rangle
=
\frac{1}{5},
\end{equation}
which gives
\begin{equation}
\langle\kappa\rangle_{\mathrm{powder}}=0.
\end{equation}
This result does not imply that the magnetization buildup vanishes in a powder. The optically prepared density matrix is defined in the crystal frame and therefore rotates with the crystallite. The initial state and the orientation-dependent factor $\kappa$ are consequently correlated, so the powder average of the magnetization cannot be obtained by multiplying the separate averages. For the assumed cubic-symmetry initial state discussed further in section \ref{sec:SI_initial_state_echo}, the shared $\kappa$ dependence for both leads to a numerically evaluated peak amplitude of the powder average that is $3.4$ smaller compared to the aligned crystallite. Additionally, the time of the maximum signal is delayed by approximately a factor of $1.6$. 

How the initial state depends on the direction of the crystal axis is a consequence of the assumed cubic symmetry and not a measured property as the aligned-crystal measurements only pin the populations for that orientation. As a conservative estimate we also regard the peak amplitude for the case where it is only these populations which follow the crystal orientation and here the reduction is a factor of $5.7$ with a similar delay.

\subsection{Numerical treatment of inhomogeneous broadening}
\label{sec:SI_inhomogeneous_broadening}

Static inhomogeneous broadening was modeled by adding a resonance-offset term $\Delta\hat{S}_{z}$ to the Hamiltonian and averaging the resulting signal over a Lorentzian distribution,

\begin{equation}
L(\Delta)
=
\frac{1}{\pi}
\frac{\Gamma}{\Delta^{2}+\Gamma^{2}},
\label{eq:SI_lorentzian}
\end{equation}
where $\Gamma$ is the half-width at half-maximum.

Without a refocusing pulse, the ensemble-averaged magnetization buildup is rapidly suppressed by the distribution of static resonance offsets. Applying the transverse $\pi$ pulse recovers the magnetization amplitude predicted for the inhomogeneous-broadening-free evolution, apart from small corrections caused by the finite microwave Rabi frequency and pulse duration. A sweep of the Hahn-echo delay therefore provided an indirect measurement of the free evolution generated by $\hat{H}_{a}^{\mathrm{eff}}$.

\subsection{Initial state, echo modulation, and population constraints}
\label{sec:SI_initial_state_echo}

The defect defines the states which are populated by the optical cycle, so we assume the cubic zero-field levels to define the initial state. Here, $\hat{H}_a$ before the rotation into the field-aligned basis defines a doublet $E$ spanned by the states $\ket{0}$ and $(\ket{+2}+\ket{-2})/\sqrt2$, and the triplet $T_2$ spanned by $\ket{\pm1}$ and $(\ket{+2}-\ket{-2})/\sqrt2$. Due to this symmetry, we assume the populations within $E$ and $T_2$ each to be equal, so that with the corresponding projectors $P_E$, $P_T$, the initial state after ideal laser illumination and in the crystal aligned basis is given by
\begin{equation}
    \rho'(0) = p_E P_E + p_T P_T,\qquad 2p_E+3p_T=1,
\end{equation}
which is unique up to a single free parameter. Viewed in the field-aligned basis, the shared symmetry with the spin Hamiltonian allows us to write $\tfrac{\hat{H}_a}{a\hbar}=R \big(\tfrac{3}{5}P_E-\tfrac{2}{5}P_T\big)R^\dagger$, and with this the same state can be rewritten as a fully mixed contribution plus a traceless one. Now, in the field-aligned basis
\begin{equation}
\rho(0)=\dfrac{\boldone_5}{5}+w\,\tfrac{\hat{H}_a}{a\hbar},\qquad w=p_E-p_T\in\left[-\tfrac{1}{3},\tfrac{1}{2}\right]
\end{equation}
becomes the state populated by the laser where $\tfrac{\hat{H}_a}{a\hbar}$ describes the defect-intrinsic spin-order and a spin-order weight $w$ its strength.

In the high field limit, and with laser illumination times exceeding coherence lifetimes, the overall effective state retains only the populations in the field-aligned basis which gives our assumed overall initial state:
\begin{equation}\label{eq:SI_initial_state}
\rho^{\mathrm{eff}}(0)=\dfrac{\boldone_5}{5}+w\,\kappa\, \hat{O}^{(4)}.
\end{equation}

For the populations themselves we use the notation $\rho^{\mathrm{eff}}(0)=\operatorname{diag}(p_{2},p_{1},p_{0},p_{1},p_{2})$ which for the aligned case with $\kappa = 1$ corresponds to $p_0=p_E$, $p_1=p_T$ and $p_2=(p_E+p_T)/2$.

This model is consistent with the absence of detectable magnetization immediately after optical preparation. The measurements do not exclude unequal populations within $E$ or $T_2$ which would add a rank-$2$ term that $P_E,P_T$ cannot express. Where we test for such a term we use
\begin{equation}
\rho(0)=\dfrac{\boldone_5}{5}+w\big(\tfrac{\hat{H}_a}{a\hbar}+x\,\frac{S'^{2}_z-2\cdot\boldone_5}{\sqrt{20}}\big),    
\end{equation}
which in the aligned case becomes $\rho^{\mathrm{eff}}(0)=\boldone_5/5+w\big(\hat{O}^{(4)}+x\,\hat{O}^{(2)}\big)$. Here, $\hat{O}^{(2)}$ is proportional to the strain Hamiltonian $H_D^\text{eff}$ and has the same norm as $\hat{O}^{(4)}$, so that $x$ is the relative amplitude of the rank-$2$ term.

For the analytical treatment of the echo modulation, the crystal and laboratory frames are taken to coincide, $(\theta_{\mathrm{ori}},\chi)=(0,0)$ with $\kappa=1$, and the microwave preparation pulse is treated in the hard-pulse limit, $\Omega\gg |a|$. Hyperfine couplings and homogeneous relaxation are neglected during the short free-evolution interval. These approximations are used to derive the two-frequency echo response; the full Hamiltonian, including the ${}^{13}\mathrm{C}$ hyperfine interaction, is retained for the physical description of the defect and polarization transfer.

For a hard preparation pulse about the laboratory $x$ axis, let $\theta$ denote the rotation (flip) angle of the first pulse in the echo sequence. The crystallite-orientation Euler angle is denoted $\theta_{\mathrm{ori}}$ to distinguish it from this pulse angle. The analytical transverse magnetization is
\begin{equation}
\begin{aligned}
\langle \hat{S}_{x}\rangle(t)
={}&-\frac{1}{2}\sin(2\theta)
\Bigg\{
3\left[q\sin^{2}(\theta)-2(p_{0}-p_{1})\right]\sin\big((a-D)\,t\big)\\
&\qquad+
\left[q\sin^{2}(\theta)+4(p_{1}-p_{2})\right]
\sin\left((\frac{a}{2}+3D)\,t\right)
\Bigg\}, \\
\langle \hat{S}_{y}\rangle(t) ={}& 0,
\end{aligned}
\label{eq:SI_analytic_signal}
\end{equation}
where
\begin{equation}
q=3(p_{0}-p_{1})+(p_{2}-p_{1}).
\label{eq:SI_q}
\end{equation}
A pulse about the laboratory $y$ axis exchanges the roles of $\langle\hat{S}_{x}\rangle$ and $\langle\hat{S}_{y}\rangle$. The overall factor $\sin(2\theta)$ shows that the signal vanishes for $\theta=0$, $\pi/2$, and $\pi$ within the hard-pulse model. Thus, a conventional $\pi/2$ preparation pulse is not optimal for generating the transverse magnetization in this multilevel system.

For our state description with $x=0$, $p_0-p_1=w$, $p_1-p_2=-w/2$ and $q=\tfrac{7}{2} w$, the first line simplifies to
\begin{equation}
    \langle \hat{S}_x \rangle(t) 
    = \dfrac{w}{4}
    \sin(2\theta) (4-7\sin^2\theta)
    \left\{  3\sin\big((a-D)\,t\big)+\sin\left((\frac{a}{2}+3D)\,t\right)\right\}.
\end{equation}

\begin{figure}[htbp]
    \centering
    \includegraphics[width=\textwidth]{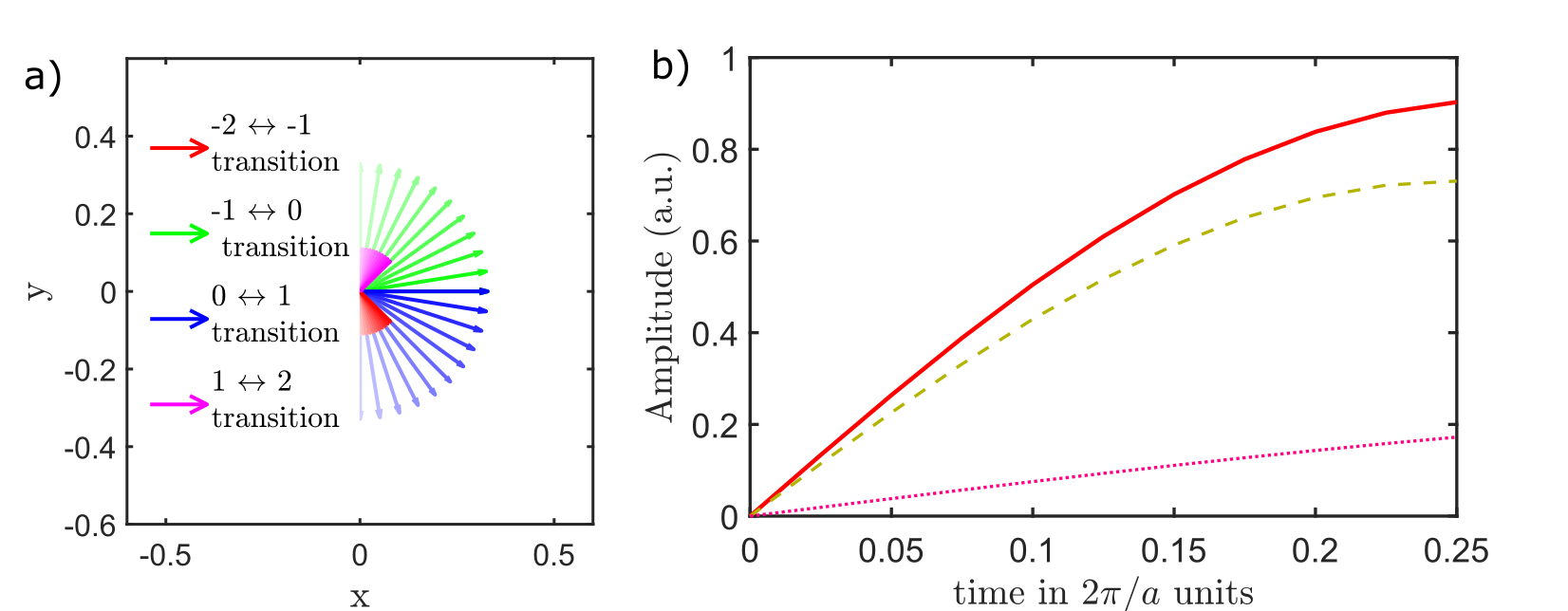}
    \caption{
    Simulated evolution of the single-quantum coherences and transverse magnetization of the $S=2$ quintet following a $\pi/6$ microwave pulse.
    (a) Single-quantum coherences represented as vectors in the $xy$ plane. The arrows correspond to the coherences associated with the transitions $m_S=-2\leftrightarrow-1$ (red), $m_S=-1\leftrightarrow0$ (green), $m_S=0\leftrightarrow1$ (blue), and $m_S=1\leftrightarrow2$ (magenta). The arrows are shown at successive times, with lighter colors indicating earlier times and darker colors indicating later times.
    (b) Free evolution of the total transverse magnetization $\langle\hat{S}_{x}\rangle$ (red solid line) and its decomposition into contributions from the central transitions $m_S=-1\leftrightarrow0$ and $m_S=0\leftrightarrow1$ (olive dashed line), and the outer transitions $m_S=-2\leftrightarrow-1$ and $m_S=1\leftrightarrow2$ (magenta dotted line).
    The evolution is calculated over $t\in[0,0.25]\times2\pi/|a|$.
    }
    \label{fig:SI_pulse_evaluation}
\end{figure}

The evolution of the single-quantum coherences following a $\pi/6$ microwave pulse for $D=0$ is illustrated in Fig.~\ref{fig:SI_pulse_evaluation}. The individual coherences are represented as complex vectors in the $xy$ plane, with their real and imaginary parts corresponding to the vector components [Fig.~\ref{fig:SI_pulse_evaluation}(a)]. The total transverse magnetization $\langle\hat{S}_{x}\rangle$ is obtained by summing the contributions from the four adjacent spin transitions. These contributions can be grouped into two components with distinct oscillation frequencies, corresponding to the central and outer transitions, respectively [Fig.~\ref{fig:SI_pulse_evaluation}(b)].

\FloatBarrier

\subsubsection{Fitting the experimental results}
\label{SI_fitting_T2}
To describe the experimental echo-amplitude modulation, we add a shared stretched exponential lifetime $T_2$ and stretch $n$. To account for sample strain, we use $D$ for the average strength
and assume a Lorentzian distribution across the sample with half-width
$\Gamma_D$, together with a Gaussian width $\sigma_D$. The latter affect the signal by reducing the lifetime $T_2$ while influencing the $a/2$ frequency contribution $3$ times more strongly than the $a$ contribution.

Thus, in the fully general case, the echo-amplitude modulation is fitted with
\begin{align}\label{eq:SI_echo_fit}
S(\tau_{\mathrm{fit}})
={}&
\exp\big(-(\tau_{\mathrm{fit}}/T_2)^n\big)
\Big[  \\
&\qquad  
A_{1}\exp(-\Gamma_D \tau_{\mathrm{fit}}-\tfrac{(\sigma_D \tau_{\mathrm{fit}})^2}{2})\,\sin\big((a-D)\tau_{\mathrm{fit}}\big)  \\
&\qquad  +
A_{2}\exp(-3\Gamma_D \tau_{\mathrm{fit}}-\tfrac{(3\sigma_D \tau_{\mathrm{fit}})^2}{2})\,\sin\big((a/2+3D)\tau_{\mathrm{fit}}\big)
\Big], \nonumber
\end{align}
where $\tau_{\mathrm{fit}}$ denotes the total free-evolution time used in the fit. For a conventional Hahn-echo sequence with an interpulse delay $\tau_{\mathrm{seq}}$, $\tau_{\mathrm{fit}}=2\tau_{\mathrm{seq}}$.

For our main model we set $A_2=A_1/3$ which corresponds to an initial state with pure cubic spin order and $x=0$, $n=1$ that is a trivial T$_2$ stretch exponent, and a purely Lorentzian strain distribution $\sigma_D=0$. The remaining free parameters are $A_1, a, T_2, D, \Gamma_D$. For the simple strain-free model we further set $D=0,\Gamma_D=0$. For the natural abundance $^{13}$C sample, we additionally set $a=(2\pi)\,16.2~\mathrm{kHz}$ as the $^{13}$C sample-data predominantly resolves a single frequency contribution $(a-D)$ and by itself does not establish the size of the individual terms $a,D$.

The other fit parameters and combinations are used to test whether the fit results depend on the model choice. Here $A_1$ is always a free parameter and non-free parameters are set to the above values.

To estimate the fit quality, we use the root-mean-square-error (RMS) of a fit and compare it to a white noise estimate which we calculate through the RMS of the tail of the data, which is $2\tau > 400~\mu\mathrm{s}$ for the $^{12}$C sample and $150~\mu\mathrm{s}$ for the $^{13}$C sample. An estimated RMS to noise ratio approaching $1$ then suggests that the fit captures the data well. 

We further define $T_{2,a}$ and $T_{2,a/2}$ as the times where the decay envelopes of the corresponding frequency contributions reach the overall amplitude $1/e$. For a purely exponential decay ($n=1, \sigma_D=0$), these are given by
\begin{equation*}
    T_{2,a} = (T_2^{-1}+\Gamma_D)^{-1}, \quad T_{2,a/2} = (T_2^{-1}+3\Gamma_D)^{-1}
\end{equation*}

\begin{figure}
    \centering
    \includegraphics[width=\linewidth]
    {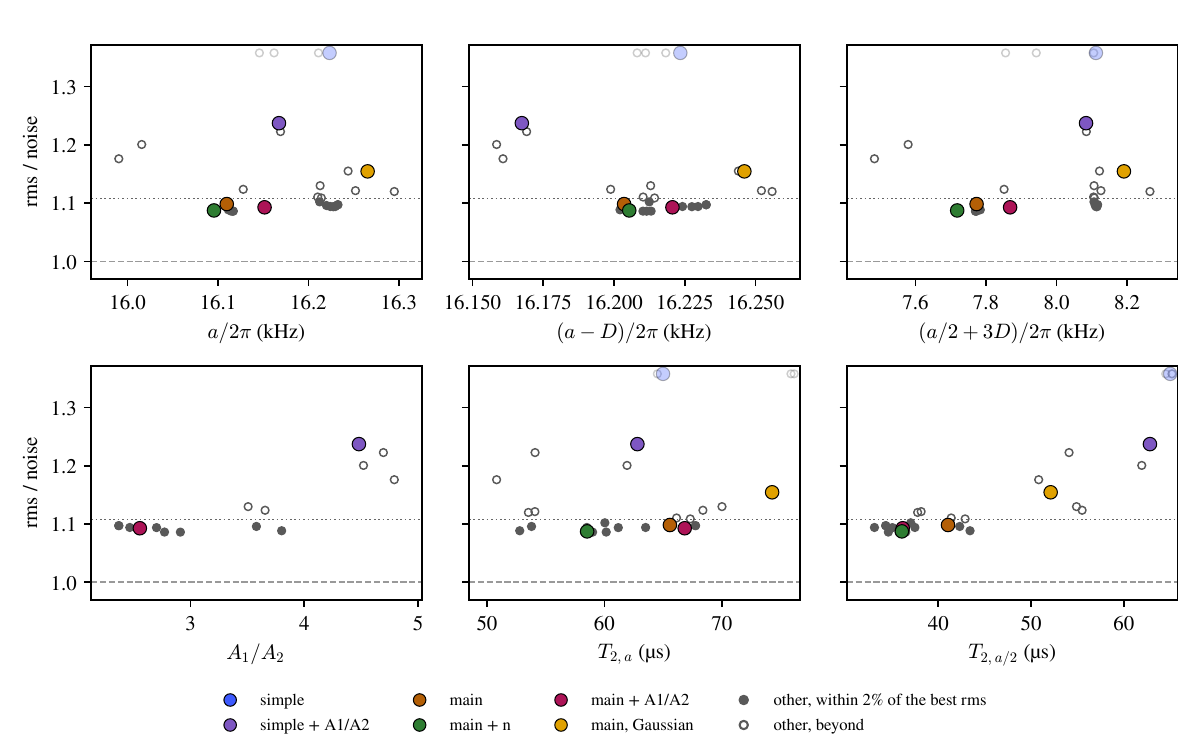}
    \caption{Parameter estimates and RMS errors for all parameter combinations of the fit model for the $^{12}$C sample. The simple and main model are marked in each panel, and additionally a few selected models which emphasize the influence of changing the simple or main model by adding a free parameter, or by replacing the Lorentzian strain distribution $\sigma_D=0$ with a Gaussian one $\Gamma_D=0$. Transparent markers lie beyond the plotted region.
    }
    \label{fig:SI_echo_fit_12C}
\end{figure}

For the HPHT grown $^{12}$C sample our simple fit yields
\begin{align*}
 |a|/(2\pi) &=16.2\,\mathrm{kHz},\\  T_2 &= 65\,\mu\mathrm{s},
\end{align*}
with an RMS error $1.66$ times the noise estimate. The main model yields
\begin{align*}
 |a|/(2\pi)&=16.1\,\mathrm{kHz},\\  
 T_2 &= 94\,\mu\mathrm{s},\\
 D/(2\pi) &= -0.09\,\mathrm{kHz}\times \tfrac{a}{|a|},\\ \Gamma_D/(2\pi) &= 0.73\,\mathrm{kHz},\\
 \rightarrow T_{2,a} &= 65.4\,\mu\mathrm{s},\\
 T_{2,a/2} &= 40.9\,\mu\mathrm{s}
\end{align*}
with an RMS error $1.10$ times the noise estimate. 
Fig.~\ref{fig:SI_echo_fit_12C} shows that while no other model achieves an RMS error that is much lower, the data is equally compatible with models which set $|a|/(2\pi)$ in the range $[16.1,\ 16.3]\,\mathrm{kHz}$.
The amplitude ratio $A_1/A_2$ panel similarly shows that the data is fully compatible with our assumed cubic spin-order weight $w$ with $A_1/A_2=3$, but does not rule out models with either larger or smaller ratios and thus $x\neq 0$ for the initial state.

The fit yields an effective value of
$|a|/(2\pi)=16.2\pm0.1$~kHz, where the uncertainty
reflects the fit-model dependence. The magnetic field was aligned approximately along the
$\langle100\rangle$ crystal direction, with an estimated angular
uncertainty of up to $3^\circ$ (see section~5.2 in the main text). The angular uncertainty
was conservatively estimated by taking into account the finite
linewidth of the P1 hyperfine features, which limits the precision
with which their coalescence can be determined. This misalignment
introduces an additional uncertainty through the orientation factor
$\kappa$. Taking this contribution into account, we report
$|a|/(2\pi)=16.2\pm0.3~\mathrm{kHz}$ in the main text.

For the CVD grown natural-abundance $^{13}$C sample, the simple model with free $a$ yields
\begin{align*}
 |a|/(2\pi) &=19.25\,\mathrm{kHz},\\  T_2 &= 22\,\mu\mathrm{s},
\end{align*}
with an RMS error $1.33$ times the noise estimate. 
Allowing for distinguishing the influence of strain $D$ on the main frequency contribution $(a-D)$ and setting $a/(2\pi)=16.2\,\mathrm{kHz}$ with the main model gives
\begin{align*}
 T_2 &= 26\,\mu\mathrm{s},\\
 D/(2\pi) &= -1.83\,\mathrm{kHz}\times \tfrac{a}{|a|},\\ 
 \Gamma_D/(2\pi) &= 2.58\,\mathrm{kHz},\\
 \Rightarrow T_{2,a} &= 18.4\,\mu\mathrm{s},\\
 T_{2,a/2} &= 11.5\,\mu\mathrm{s}
\end{align*}
with an RMS error $0.99$ times the noise estimate.

\begin{figure}
    \centering
    \includegraphics[width=\linewidth]
    {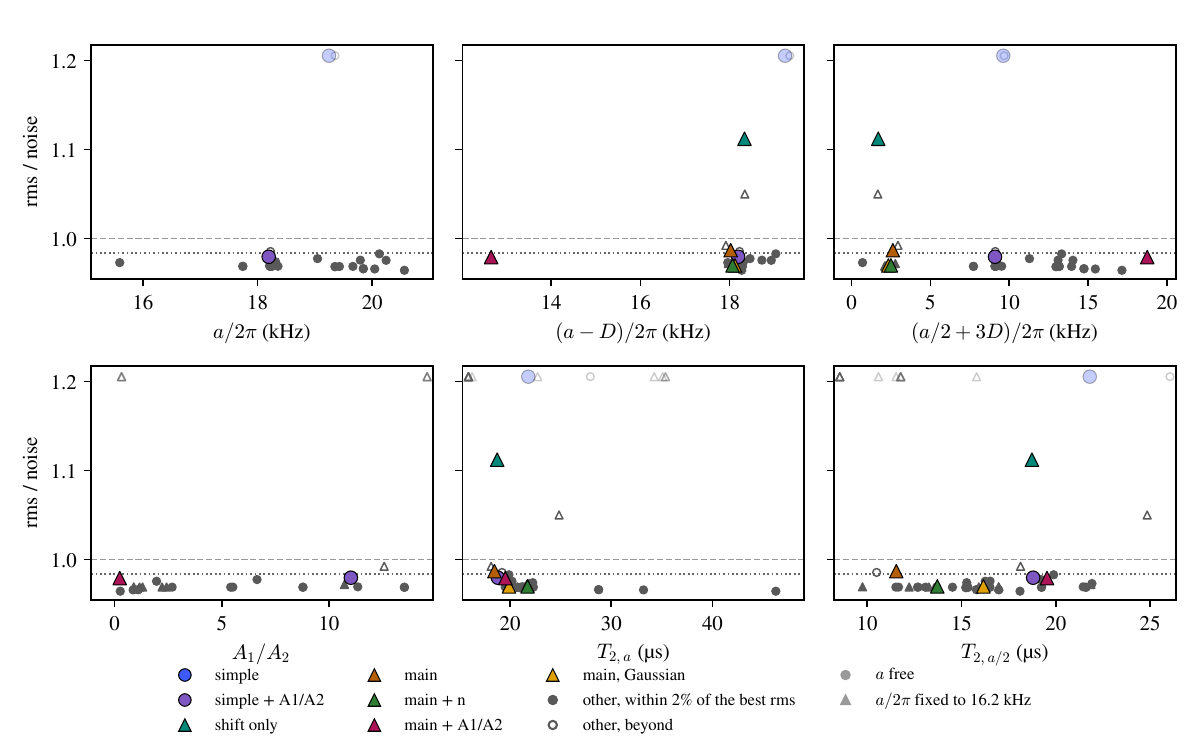}
    \caption{Parameter estimates and RMS errors for all parameter combinations of the fit model for the $^{13}$C sample. The simple and main model are marked in each panel, and additionally a few selected models which emphasize the influence of changing the simple or main model by adding a free parameter, or replacing the Lorentzian strain distribution $\sigma_D=0$ with a Gaussian one $\Gamma_D=0$.
    All models with $a$ fixed use a triangle marker and models with free $a$ use a circular marker. Transparent markers lie beyond the plotted region.
    }
    \label{fig:SI_echo_fit_13C}
\end{figure}

Fig.~\ref{fig:SI_echo_fit_13C} shows the estimates for other models and in this case some models do achieve an RMS error level that is slightly more than $2\,\%$ lower than that of our main model: e.g. allowing for the stretched exponential decay with $n$ free (the main$+$n line) suggests $n=1.2$ with RMS error of $0.97$ and the other parameter shifted slightly.
Models with free $a$ parameter (circular markers) lead to a wide range of fitted values while not strongly improving the fit quality. The reason is that in the data, the $(a/2+3D)$ component is strongly suppressed such that only the $(a-D)$ component is constrained. The model "main $+$ A1/A2" deviates here as it chooses $D$ such that the $(a/2+3D)$ term describes the high frequency component.

\subsection{Estimate of the absolute optical polarization from the \texorpdfstring{$V^{-}$}{V-} reference signal}
\label{sec:SI_absolute_polarization}

\begin{figure}[htbp]
    \centering
    \includegraphics[width=0.75\linewidth]
    {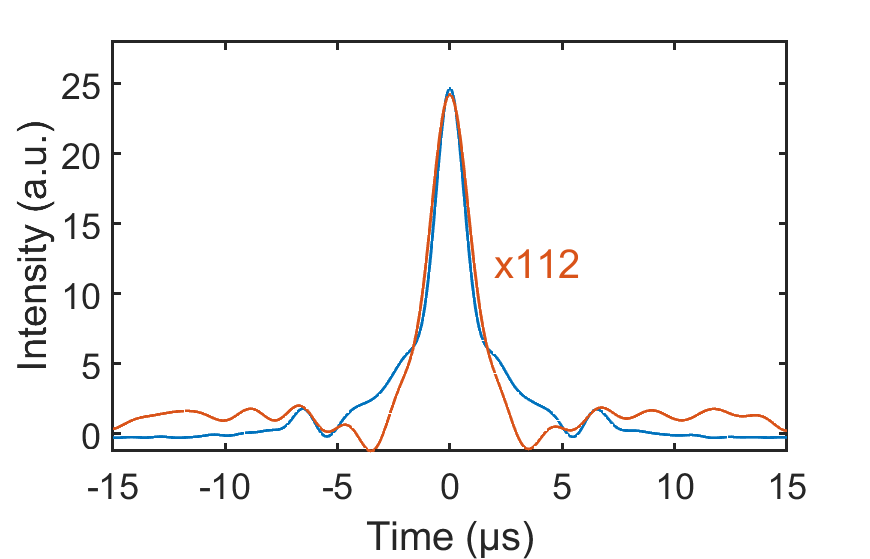}
    \caption{
    Comparison of the measured Hahn-echo signals of the
    $V^0({}^{5}A_2)$ (blue) and $V^-$ centers (red), acquired
    under identical experimental conditions. The $V^-$ echo
    intensity is multiplied by a factor of 112 to facilitate
    comparison with the $V^0$ echo signal. Both experimental
    echo signals were acquired starting at $t=0$ and are mirrored
    in this plot for visualization. The corrected echo-amplitude
    ratio is used to estimate the spin-order weight $w$.
    }
    \label{fig:SI_V0_Vminus_echo_comparison}
\end{figure}

The absolute scale of the optically generated spin order is constrained by comparing the echo signals of the optically populated $V^{0}({}^{5}A_{2})$ state and the thermally populated $V^{-}$ reference. Both signals were measured under identical experimental conditions. Fig.~\ref{fig:SI_V0_Vminus_echo_comparison} shows the measured echo signals, yielding a corrected amplitude ratio of 112.

The analysis assumes that the $V^{0}({}^{5}A_{2})$ state is populated through optical excitation and subsequent ionization of $V^{-}$ centers. Under this assumption, the concentration of generated quintet centers cannot exceed the initial $V^{-}$ precursor concentration. We therefore consider the maximum conversion case, corresponding to complete conversion of the available $V^{-}$ centers into the optically populated quintet state. Any incomplete conversion would imply a larger spin-order weight per generated quintet center.

The maximum simulated $V^{-}$ reference echo amplitude is $2.635\times10^{-4}$, whereas the calculated $V^{0}$ echo amplitude for $w=1/2$ is $0.7885$. Applying the experimentally determined scaling factor of 112 to the $V^{-}$ reference amplitude yields $2.9512\times10^{-2}$. Comparing this value with the simulated $V^{0}$ response gives
\begin{equation}
|w| \geq
\frac{1}{2}
\frac{112\times(2.635\times10^{-4})}{0.7885}
\approx 0.0187.
\label{eq:SI_peff_estimate}
\end{equation}

This estimate provides a conditional lower bound on the spin-order weight, based on the assumed $V^{-}\rightarrow V^{0}$ conversion pathway and the corresponding reference to signal comparison. It does not represent a direct measurement of the individual spin-sublevel populations.

\subsection{Polarization transfer for $|A_{zx}|<|a|$ and magic-angle sequences}
\label{sec:SI_polarization_transfer}

The fourth-order parameter $a$ remains active during polarization transfer and can limit transfer when the electron--nuclear coupling $A_{zx}$ is smaller than $|a|$. Simulations in this regime show reduced nuclear-spin polarization compared with the ideal fully transferred value. For the weakest coupling considered, $A_{zx}\approx(2\pi)\times4~\mathrm{kHz}$, the nuclear spin reaches approximately half of its maximum magnetization. 

Magic-angle sequences can reduce the effect of the fourth-order term during transfer. For the Hamiltonian considered here, the angles that suppress this term are $\beta=30.56^\circ$ and $70.12^\circ$ which can be used to replace the magic angle in the magic-angle polarisation sequences from \cite{korzeczekPHIPSequencesDipolar2026a}. A standard polarization sequence reduces $\hat{H}_{a}^{\mathrm{eff}}$ but does not fully suppress it. For PulsePol~\cite{Schwartz2018PulsePol}, the generalized sequence with $\varphi=\pi/4$ is appropriate for the symmetry in the $x$--$y$ plane; $\varphi=\pi/2$ does not provide the required averaging.

\section{Spin properties of the isotopically purified $^{12}\mathrm{C}$ diamond} \label{sec:SI_spin_prop_12C}

\begin{figure}[htbp]
    \centering
    \includegraphics[width=\textwidth]{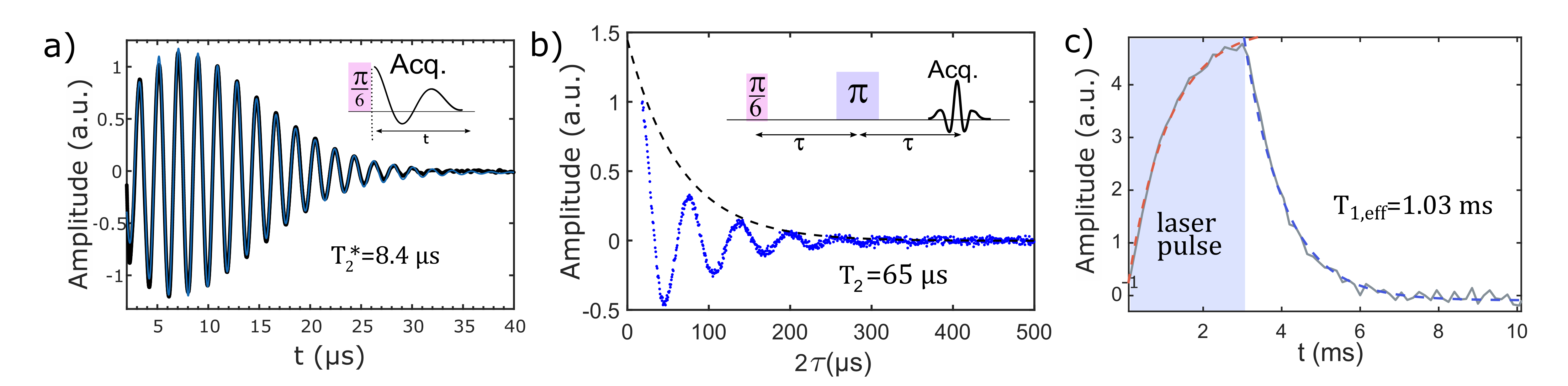}
    \caption{
   Spin properties of the $V^0$ ($^5A_2$) state in isotopically
purified $^{12}\mathrm{C}$ diamond. (a) Free-induction decay,
yielding $T_2^* = 8.4~\mu\mathrm{s}$. (b) Hahn-echo decay,
yielding $T_2 = 65~\mu\mathrm{s}$, estimated using the simple
strain-free model described in Supplementary Note~\ref{SI_fitting_T2}.
The black dashed line represents the exponential contribution to
the fit. (c) Polarization lifetime,
yielding an effective lifetime of $T_{1,\mathrm{eff}} =
1.03~\mathrm{ms}$.
    }
    \label{fig:spin_properties_12C}
\end{figure}

The free-induction decay, Hahn-echo decay, and polarization lifetime of the isotopically purified $^{12}\mathrm{C}$ diamond sample are shown in Fig.~\ref{fig:spin_properties_12C}. The sample exhibits a dephasing time of $T_2^* = 8.4~\mu\mathrm{s}$, a Hahn-echo coherence time of $T_2 = 65~\mu\mathrm{s}$, and an effective polarization lifetime of $T_{1,\mathrm{eff}} = 1.03~\mathrm{ms}$. These values are higher than those measured for the natural-abundance $^{13}\mathrm{C}$ diamond sample discussed in the main text. Although the improved coherence properties are consistent with a reduced $^{13}\mathrm{C}$ nuclear-spin bath in the isotopically purified sample, the differences cannot be attributed exclusively to the isotopic composition. The two samples originate from different sources and may also differ in their concentrations of other defects, impurity composition, and strain, which could additionally contribute to the observed differences in spin coherence and polarization lifetime.

The initial increase in the FID amplitude arises from the coherent
buildup of the signal, rather than from the dephasing dynamics.
This buildup is described by the oscillatory contribution
\begin{equation}
3\sin(at)+\sin\left(\frac{at}{2}\right).
\end{equation}
As the free-evolution time increases, the coherent buildup competes
with dephasing, resulting in an initial increase followed by a
decrease in the observed FID amplitude. The FID was fitted using the full strain-free expression described in Section~5.3 of the main text. The exponential term describes the inhomogeneous dephasing, while the sine terms account for the coherent evolution of the transverse magnetization under the fourth-order spin interaction. The additional cosine term describes the modulation arising from the resonance detuning.

The measured $T_2^*$ decays do not start at zero delay because the pulsed-EPR instrument requires a short protection interval immediately after the microwave pulse, during which the detector is blanked to protect the receiver electronics from the strong excitation signal. Consequently, the earliest portion of the free-induction decay is not experimentally accessible, leading to an apparent offset in the measured traces. This instrumental dead time does not affect the extracted decay constants within the fitting uncertainty.

\subsection{Optimization of nuclear hyperpolarization}

\subsubsection{Comparison of laser wavelength in low laser power regime} 

\begin{figure}[htbp]
    \centering
    \includegraphics[width=0.7\textwidth]{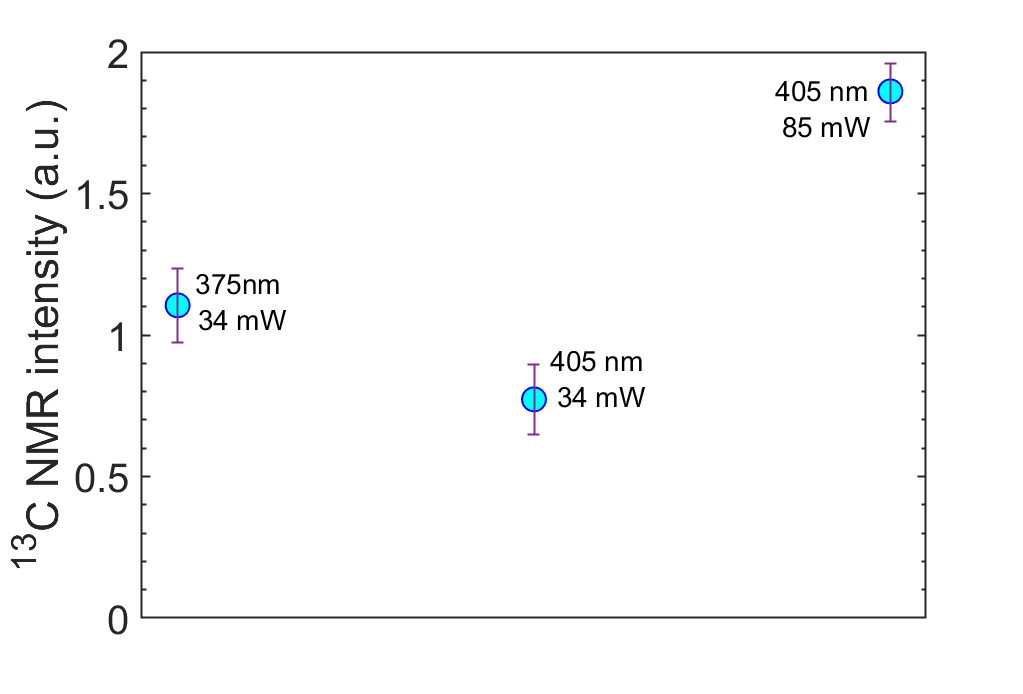}
    \caption{
 Comparison of the hyperpolarized $^{13}\mathrm{C}$ NMR signal intensity obtained under 375 nm and 405 nm laser excitation. The corresponding laser powers are indicated next to each data point. Each data point was accumulated three times. Error bars indicate the 95\% confidence intervals of the fitted signal amplitudes.
    }
    \label{fig:wavelength_optimization}
\end{figure}

The effect of the excitation wavelength on the efficiency of nuclear
hyperpolarization was investigated using 375 nm and 405 nm laser
excitation (Fig.~\ref{fig:wavelength_optimization}). At the same laser power of 34 mW, excitation
at 375 nm results in an approximately 1.4-fold higher
hyperpolarized $^{13}\mathrm{C}$ NMR signal compared with
405 nm excitation. This indicates that UV excitation can provide
an advantage for nuclear hyperpolarization under the investigated
conditions. However, excitation at 405 nm also yielded a
substantially stronger hyperpolarized signal at higher laser
powers. At a reference laser power of 85 mW, the signal was
already considerably enhanced, while higher powers were used
in the subsequent experiments, highlighting the benefits of
higher-power excitation at this wavelength. Each data point was accumulated three times. Error bars indicate the 95 \% confidence intervals of the fitted signal amplitudes.

\FloatBarrier
\subsubsection{Dependence on the laser power}

\begin{figure}[htbp]
    \centering
    \includegraphics[width=0.7\textwidth]{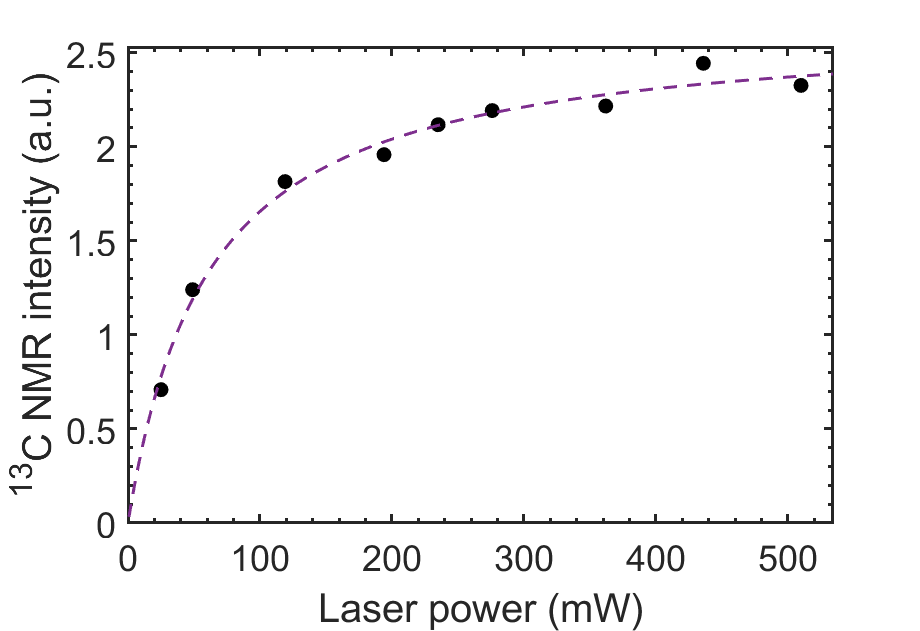}
    \caption{
    Hyperpolarized $^{13}\mathrm{C}$ NMR signal intensity as a
    function of 405~nm laser power. Black circles represent the
    experimental data. The dashed line is a guide to the eye.
    }
    \label{fig:laser_power_optimization}
\end{figure}

To further investigate the effect of 405~nm excitation, the
hyperpolarized $^{13}\mathrm{C}$ NMR signal intensity was measured
as a function of laser power (Fig.~\ref{fig:laser_power_optimization}).
The signal intensity increased with increasing laser power,
consistent with an increase in the population of the polarized
$V^{0}({}^{5}A_{2})$ state and, consequently, a higher efficiency
of nuclear hyperpolarization. At higher laser powers, the increase
in signal intensity became less pronounced, indicating a tendency toward saturation. This behavior may be associated with competing effects, such as photoionization and sample heating under intense
illumination. In particular, photoionization may affect the spin properties of the $V^{0}({}^{5}A_{2})$ state and the $^{13}\mathrm{C}$ nuclear spins, thereby reducing the efficiency of nuclear hyperpolarization. Sample heating may also contribute to the observed saturation, potentially limiting the spin
polarization of the $V^{0}({}^{5}A_{2})$ state and thereby
reducing the efficiency of nuclear hyperpolarization.

Based on these measurements, a laser power of 436~mW was selected
for subsequent experiments.

\FloatBarrier
\subsubsection{Dependence on the locking pulse duration}

\begin{figure}[htbp]
    \centering
    \includegraphics[width=0.7\textwidth]{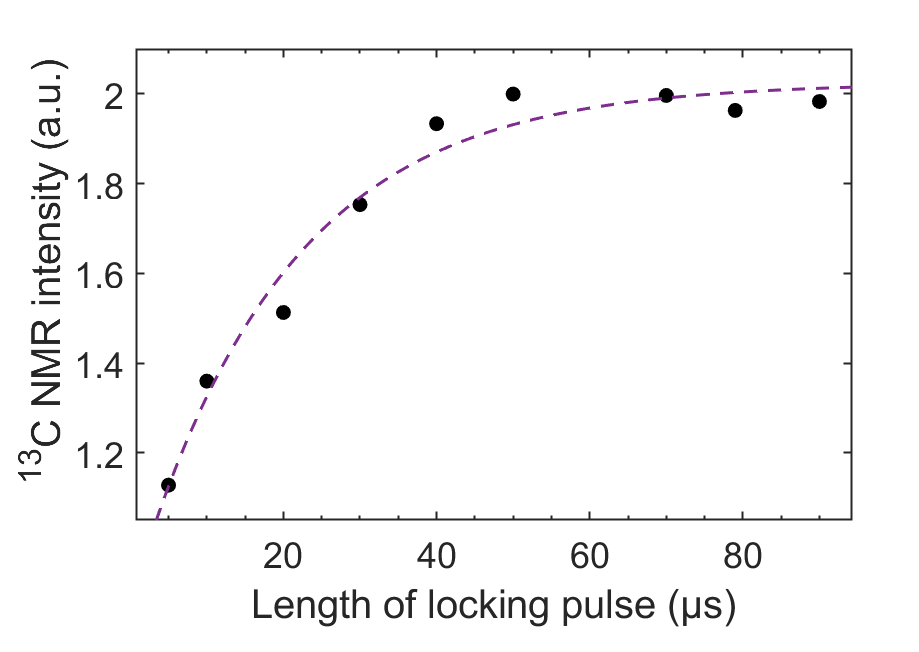}
    \caption{
    Dependence of the hyperpolarized $^{13}\mathrm{C}$ NMR signal
    intensity on the locking pulse duration. Black circles represent
    the experimental data. The dashed line is a guide to the eye.
    }
    \label{fig:locking_pulse_optimization}
\end{figure}

The efficiency of nuclear polarization transfer was further investigated as a function of the locking pulse duration. As shown in Fig.~\ref{fig:locking_pulse_optimization}, the $^{13}\mathrm{C}$ NMR signal intensity increased with increasing locking pulse duration and reached a plateau at approximately $50~\mu\mathrm{s}$.

\FloatBarrier

\subsubsection{Buildup of $^{13}\mathrm{C}$ nuclear hyperpolarization}

The buildup of the hyperpolarized $^{13}\mathrm{C}$ NMR signal was
measured under continuous laser excitation. The signal intensity as a function of polarization time was fitted using a
stretched-exponential function,
\begin{equation}
    s(t) = A \left[1 -
    \exp\left(-\left(\frac{t}{T_{\mathrm{pol}}}\right)^\beta\right)
    \right],
    \label{eq:polarization_buildup}
\end{equation}
where $A$ is the saturation amplitude, $T_{\mathrm{pol}}$ is the
characteristic polarization buildup time, and $\beta$ is the
stretching exponent. The fit yields a characteristic buildup time of
$T_{\mathrm{pol}} = 10.7~\mathrm{min}$ and a stretching exponent
of $\beta = 0.65$.

\begin{figure}[htbp]
    \centering
    \includegraphics[width=0.7\textwidth]{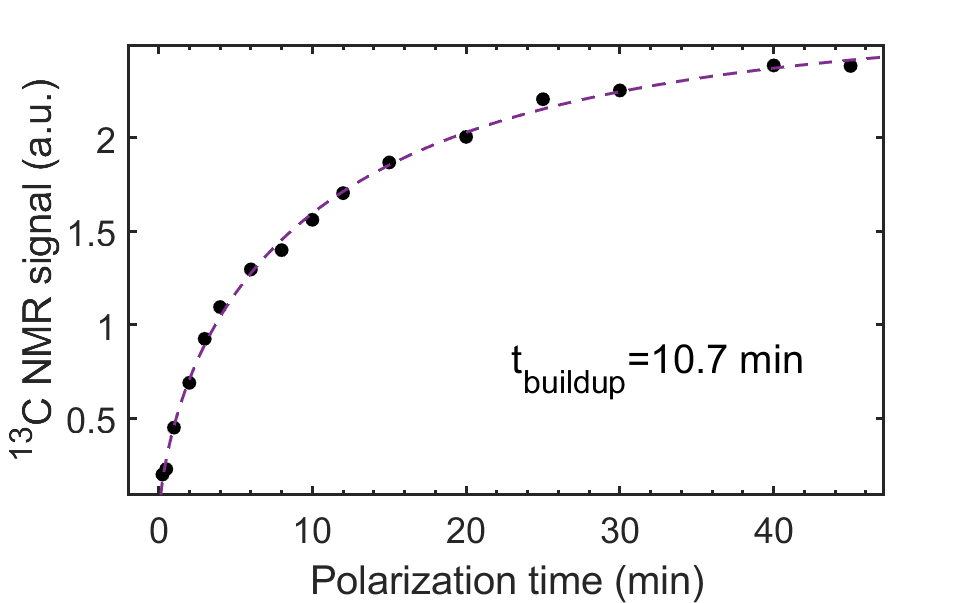}
    \caption{
   Buildup of the hyperpolarized $^{13}\mathrm{C}$ NMR signal as a
function of polarization time. Black circles represent the
experimental data, and the purple dashed line shows the fit to
the buildup curve using a stretched exponential function
(Equation~(26)). The fitted polarization buildup time is
$t_{\mathrm{buildup}} = 10.7~\mathrm{min}$.
    }
    \label{fig:13C_buildup}
\end{figure}

\subsection{$^{13}\mathrm{C}$ spin-relaxation time at 1~T}
 \label{sec:SI_13C_T1time}

\begin{figure}[htbp]
    \centering
    \includegraphics[width=0.7\textwidth]{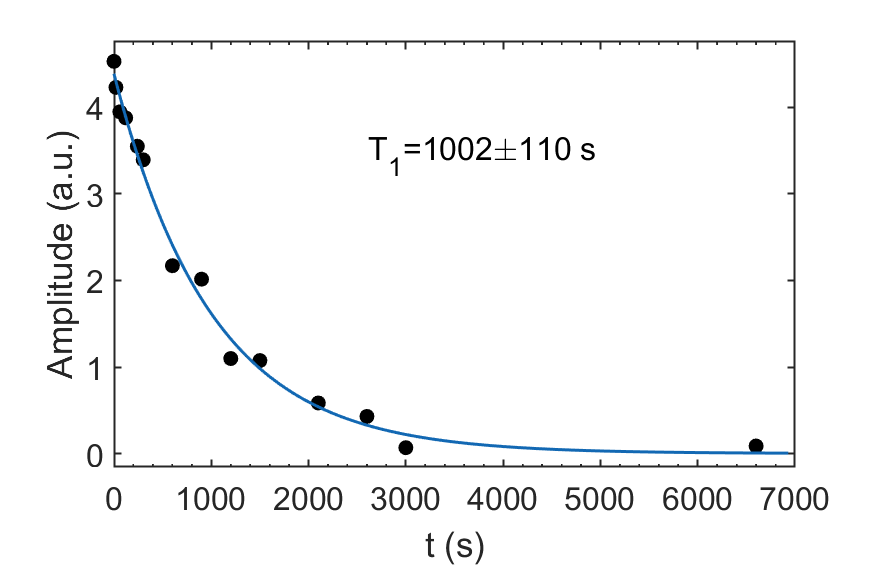}
    \caption{
Spin-lattice relaxation of hyperpolarized
$^{13}\mathrm{C}$ nuclear spins at 1~T. Black circles represent
the measured NMR signal amplitudes as a function of the delay
between hyperpolarization and detection. The blue solid line
shows a single-exponential fit, yielding
$T_1=1002\pm110~\mathrm{s}$. }
    \label{fig:13C_T1time}
\end{figure}

The longitudinal relaxation time of the hyperpolarized
$^{13}\mathrm{C}$ nuclear spins was measured at a magnetic
field of 1~T. Following the hyperpolarization procedure,
the delay between the end of polarization and NMR detection
was increased, and the decay of the
hyperpolarized NMR signal was recorded. The signal amplitude
was fitted using a single-exponential decay function,
\begin{equation}
S(t)=S_0\exp\left(-\frac{t}{T_1}\right),
\label{eq:13C_T1_1T}
\end{equation}
where $S_0$ is the initial signal amplitude and $t$ is the
delay between hyperpolarization and NMR detection. The fit
yields a longitudinal relaxation time of
$T_1=1002\pm110~\mathrm{s}$.








\bibliographystyle{unsrt}
\bibliography{references}